\pdfoutput=1
\documentclass[11pt,a4paper]{article}

\usepackage{booktabs}
\usepackage{jheppub}
\usepackage{capt-of}
\usepackage{comment}
\usepackage{siunitx}
\usepackage{amssymb}
\usepackage{enumitem}   
\usepackage[english]{babel}
\usepackage{url}
\usepackage{mathtools}
\usepackage{soul}
\usepackage{bbold}
\usepackage{slashed}
\usepackage{multirow}
\usepackage{slashed}
\usepackage{multirow}
\usepackage[usenames,dvipsnames,svgnames]{xcolor}
\usepackage{appendix}
\usepackage{braket}
\usepackage{graphicx}
\usepackage{subcaption}
\usepackage[normalem]{ulem}
\usepackage{hyperref}

\begin{document}

\title{
Cored or dissolved: the fate of unstable strings in SU(2) gauge theories
}

\author[a]{Simone Blasi,}
\author[b]{Maxime Grandjean,}
\author[c]{Yu Hamada,}
\author[b]{Alberto Mariotti}

\affiliation[a]{Deutsches Elektronen-Synchrotron DESY, Notkestr. 85, 22607 Hamburg, Germany}
\affiliation[b]{Theoretische Natuurkunde and IIHE, Vrije Universiteit Brussel, \& The International
Solvay Institutes, Pleinlaan 2, B-1050 Brussels, Belgium}
\affiliation[c]{Department of Physics, The University of Osaka,
Machikaneyama-cho, Toyonaka, Osaka 560- 0043, Japan}

\emailAdd{simone.blasi@desy.de}
\emailAdd{Maxime.Achille.G.Grandjean@vub.be}
\emailAdd{yu.hamada@het.phys.sci.osaka-u.ac.jp}
\emailAdd{Alberto.Mariotti@vub.be}

\preprint{\begin{tabular}{r}OU-HET-1345\\ DESY-26-194\end{tabular}}

\abstract{
String solutions embedded in a gauge group larger than $U(1)$ with a simply
connected vacuum manifold are not protected by topology, and can be classically unstable
depending on the parameters of the theory.
We determine the outcome of this instability by following the real-time evolution of perturbed strings on the lattice, including the full non-abelian gauge dynamics. In the minimal model realizing $SU(2)\to U(1)\to 1$, often invoked to explain the gravitational-wave signal at Pulsar Timing Arrays (PTAs) with metastable strings, we 
find two possible fates: For a large hierarchy between the two symmetry-breaking scales, the string relaxes to a new classically stable solution with lower tension and a scalar condensate in its core; this occurs in a sizable part of the parameter space preferred by PTAs, where the string decay rate and the network evolution should then be revisited. For comparable 
symmetry-breaking
scales, the string instead dissolves completely: a $W$-boson condensate grows in the core and drives the fields to a configuration that is gauge-equivalent to the vacuum. We show that the same mechanism governs the decay of the electroweak $Z$-string of unit winding in the Standard Model, whose dynamics had, to the best of our knowledge, not been determined explicitly before.
}

\maketitle

\newpage

\section{Introduction}

The existence of string solutions in field theories can have important consequences in cosmology, see Ref.\,\cite{Vilenkin:2000jqa} for an extensive review. 
They are known to form a cosmic string network in the early universe,
which is of phenomenological relevance as it may source a detectable gravitational wave background that is currently searched for by the experimental collaborations, see \emph{e.g.}~\cite{NANOGrav:2023hvm,KAGRA:2025swt,Blanco-Pillado:2024aca,ET:2025xjr}.

In particular, metastable strings
have been put forward as a possible explanation of the signal detected at Pulsar Timing Arrays (PTAs) such as NANOGrav\,\cite{NANOGrav:2023hvm}
(see Refs.~\cite{Buchmuller:2020lbh,Buchmuller:2021mbb,Asl:2026zpj,Ingoldby:2025wcl,deGiorgi:2026fyx} for work on the expected GW spectrum from metastable string networks).
Metastable defects \cite{Preskill:1992ck} are cosmic defects whose stability is not protected by topological charges and hence can decay classically or quantum mechanically.
Well studied examples in this class include the electroweak string~\cite{Nambu:1977ag} of the Standard Model (SM) or the semi-local string (see \cite{Achucarro:1999it} for a review and \,\cite{Ingoldby:2025wcl,deGiorgi:2026fyx} for recent work), both characterized by a
spontaneously broken
$SU(2)\times U(1) \rightarrow U(1)$ group, where the $SU(2)$ part is either gauged or global while the $U(1)$ part is gauged.
Given that $\pi_1(SU(2)\times U(1)/U(1))$ is trivial, these strings are not topological and their possible stability depends on dynamical properties.

A simple model where non-topological strings can be made longlived (hence metastable) is a theory realizing the symmetry breaking pattern $SU(2) \to U(1) \to 1$ through the vacuum expectation value (VEV) of an adjoint and a doublet scalar field, coupled through a portal term \cite{Preskill:1992ck,Shifman:2002yi}.
The string solution is a configuration involving one component of the doublet and the $U(1)$ gauge field associated to the intermediate step, thus corresponding to an embedded
Abrikosov-Nielsen-Olesen (ANO) string \,\cite{Nielsen:1973cs, Abrikosov:1956sx}.
These strings can decay through quantum tunneling via the nucleation of a monopole-antimonopole pair, see Refs.~\cite{Chitose:2023dam,Domcke:2026xza} for computations beyond the thin-string approximation and Ref.~\cite{Tranchedone:2026lav} for the inclusion of thermal effects.
A certain hierarchy between the scales of the first and second symmetry breaking step is what can make the strings longlived.

In a previous work~\cite{Blasi:2026iyq}, some of the present Authors investigated the stability of the strings arising in the simplest $SU(2) \to U(1) \to 1$ model as a function of the fundamental particle-physics parameters, and showed the existence of regions of the parameter space where strings can be unstable already at the classical level.
This was found to be the case also for the parameter space relevant for the interpretation of the PTA signal.
In addition, it was shown in a simplified (global) version of the theory that this classical instability can lead either to the complete unwinding of the string, or to a new stable string solution  where 
additional fields compared to the ANO profile form a condensate in the string core.

In this paper, we first extend this analysis by considering the actual $SU(2)$ model with gauge fields, and show the existence of string solutions with a non trivial core involving
the full $SU(2)$ gauge fields and thus its non-abelian structure. This will have implications for the interpretation of the PTA signal in terms of metastable strings, as the presence of the core is expected to modify the quantum-tunneling decay rate as well as the network dynamics (\emph{e.g.} via friction with the plasma and a different interconnection probability). 

We then move to study the dynamics through which classically unstable strings in a different region of parameter space can instead completely dissolve (or unwind). In particular, we show how the instability leads in this case to a configuration with a $W$-boson condensate that can be shown to be gauge-equivalent to the vacuum of the theory.

Interestingly, this is the same mechanism advocated for the unwinding of the electroweak string in the SM in\,\cite{Achucarro:1999it,Achucarro:1993bu}, but never shown explicitly. To close this gap, in the final part of the paper, we study how the electroweak ($Z$) string in the SM 
dissolves precisely due to $W$-boson condensation.

\smallskip
The paper is organized as follows.
In Section \ref{Section SU2U1 model definition} we define the theory realizing the $SU(2) \to U(1) \to 1$ breaking and the ANO string solution.
In Section \ref{sec:string_core} we track the possible
instability of the standard ANO string and map the new region with stable, non-ANO, string solutions with a core.
In Section \ref{sec:dissipation_meta} we consider strings that do not form a core and study the actual dissipation mechanism in this model.
In Section \ref{sec:dissipation_ew} we focus on the electroweak string solution in the SM, and discuss in detail its dynamical unwinding through $W$-condensation. We conclude in Section \ref{sec:conclusion}.

\paragraph{Note added}
While this work was being completed, Ref.~\cite{Chitose:2026zuk} appeared where the Authors confirm the existence of the core-string solutions in the $SU(2)$ gauged model for metastable strings, as first suggested in \cite{Blasi:2026iyq}. 
Their analysis overlaps with Section~\ref{sec:string_core} of this work, and we find agreement wherever the two can be compared.

\section{Strings in $SU(2)\to U(1)\to 1$}\label{Section SU2U1 model definition}
The model we consider is that of a $SU(2)$ gauge-invariant theory which breaks spontaneously via a double phase transition: $SU(2) \xrightarrow[]{\: V\:} U(1) \xrightarrow[]{\: v\:} 1$. The first step, at scale $V$, causes the formation of monopoles, while the second step, occurring at scale $v$, gives rise to the formation of cosmic strings. In what follows, we will study the strings of the last step as embedded string solutions, and we shall neglect the presence of the first monopoles\footnote{This can be motivated by e.g. adding an intermediate inflationary phase, or by the assumption that the initial $SU(2)$ symmetry is never fully restored.}. 

The simplest model realizing this double phase transition, first proposed in \cite{Shifman:2002yi}, can be written as:
\begin{equation}
    \mathcal{L} = \frac{1}{2}(D_\mu\phi^{a})(D^{\mu}\phi^{a}) + (D_{\mu}h)^{\dagger}(D^{\mu}h) - \frac{1}{4}F_{\mu\nu}^{a}F^{a\,\mu\nu} - V(\phi, h).
    \label{Lagrangian full theory OWN model}
\end{equation}
The $SU(2)$ generators are denoted by $T^a = \sigma^a/2$. In this model, $\phi = \phi^a T^a$ ($a=1,2,3)$ is a real adjoint scalar triplet making the first phase transition happen and is the main constituents of the monopole configuration. On the other hand, $h=(h_1, h_2)^T$ is a fundamental complex scalar doublet on which the string configuration is built. The covariant derivatives are given by:
\begin{align}
    D_\mu h &= \partial_{\mu}h - \frac{ig}{2} \, \sigma^{a} A_{\mu}^{a}h,\\
    D_{\mu}\phi^{a} &= \partial_{\mu}\phi^{a} + g \,\epsilon^{abc}A_{\mu}^{b}\phi^{c},
\end{align}
and the non-abelian field strength $F_{\mu\nu} = F_{\mu\nu}^a T^a$ has components given by:
\begin{equation}
    F_{\mu\nu}^{a} = \partial_{\mu}A_{\nu}^{a} - \partial_{\nu}A_{\mu}^{a} + g\, \epsilon^{abc}A_{\mu}^{b}A_{\nu}^{c}.
    \label{eq:Def_Fmunua}
\end{equation}
The potential in Eq. \eqref{Lagrangian full theory OWN model} contains two Mexican hat potentials for the fundamental and adjoint scalar, and contains a portal term connecting both sectors:
\begin{equation}
    V(\phi, h) = \lambda \left(h_1^{\dagger}h_1 + h_2^{\dagger}h_2 - v^2\right)^2 + \tilde{\lambda} \left(\phi^{a}\phi^{a} - V^{2}\right)^{2} + \gamma \left|\left(\frac{\phi^{a}\sigma^{a}}{2} - \frac{V}{2}\right)h\right|^2.
    \label{Potential full theory own model}
\end{equation}
Here $\lambda, \tilde{\lambda}$ are the self-interaction couplings for the two sectors, and $\gamma$ dictates the interaction strength between the adjoint and fundamental scalars as modeled by the portal. 

From the model Lagrangian it is possible to derive the following system for the equations of motion:
\begin{align}
    D_{\mu}D^{\mu}\phi^{a} &= -4\tilde{\lambda}\left(\phi^{b}\phi^{b}-V^2\right)\phi^{a} - \frac{\gamma}{2}h^{\dagger}\left(\phi^{a}-V\sigma^{a}\right)h \label{EOM Full own model in h},\\
    D_{\mu}D^{\mu}h &= -2\lambda\left(h^\dagger h -v^2\right)h -\frac{\gamma}{4}\left(\phi^a \sigma^a - V\right)^2 h,\\
    D_{\nu}F^{a\mu\nu} &= g\epsilon^{abc}\phi^{b}D^{\mu}\phi^{c} + \frac{ig}{2} \left(h^{\dagger}\sigma^{a}D^{\mu}h - (D^{\mu}h)^{\dagger} \sigma^{a} h \right).\label{EOM Full own model in A}
\end{align}

\paragraph{Masses and symmetry breaking} In what follows, we work in a gauge parametrization in which the adjoint scalar has a vacuum expectation value (vev) aligned in the $\phi^3$ direction: $\braket{\phi^a} = V\delta^{a3}$, obtaining a mass $m_{\phi^3} = \sqrt{8\tilde{\lambda}}V$. The remaining adjoint scalars $\phi^1$ and $\phi^2$ mix to become massless would-be Goldstone bosons, $\phi^{\pm} = \frac{1}{\sqrt{2}}(\phi^1 \mp i \phi^2)$, around the new vacuum and generate masses for the gauge fields $A^1$ and $A^2$ which we denote by $m_W\equiv m_{A^\pm} = gV$ for later analogies with the electroweak string. We define the linear combinations $A_\mu^{\pm} = \frac{1}{\sqrt{2}}(A_\mu^1 \mp i A_\mu^2)$.

At scales below $m_W$ and $m_{\phi^3}$, the remaining symmetry is $U(1)$. The vacuum expectation value of $\phi^3$ generates a mass $m_{h_2} = \sqrt{\gamma}V$ to $h_2$ via the portal term. At scales lower than $v$, the remaining $U(1)$ symmetry breaks spontaneously, and selects a vev for the doublet as $\braket{h} = (v, 0)^T$. This final breaking generates a mass $m_{h_1}$ = $2\sqrt{\lambda} v$ to $h_1$ and $m_Z\equiv m_{A^3} = gv/\sqrt{2}$ to the third gauge field component $A^3$.

\paragraph{String solution} In the low-energy description of the theory the symmetry breaks as $U(1)\to 1$, giving rise to the formation of topological cosmic strings. When considered in the full picture, however, the strings become embedded solutions inside a $SU(2)$ theory and no longer retain their topological stability. Nonetheless, one can still make an ansatz on cosmic string solutions of the Abrikosov-Nielsen-Olesen (ANO) type \cite{Nielsen:1973cs, Abrikosov:1956sx}. Considering a string aligned with the $z$-axis, one has:
\begin{equation}
    h = \begin{pmatrix}
        v f(\rho) e^{in\theta} \\ 0
    \end{pmatrix}, \qquad A_\mu^a = \frac{2n}{g\rho} \zeta(\rho) \delta^{a3}\delta_{\mu\theta}, \qquad \phi^a = V\delta^{a3}
    \label{EqANOStringAnsatz}
\end{equation}
for $\rho^2 = x^2 + y^2$ the radius in the perpendicular plane and $\theta$ the azimuthal angle. The presence of the gauge field is there to ensure a vanishing gradient energy at spatial infinity, $D_\mu h_1 (\rho=\infty)=0$. The profiles $f(\rho)$ and $\zeta(\rho)$ can be obtained by plugging this ansatz in the Eqs. \eqref{EOM Full own model in h}-\eqref{EOM Full own model in A}, and setting the triplet and $A_\mu^{\pm}$ fields to their vacuum configuration.

The ANO string has a tension given by
\begin{equation}
    \mu_{\rm ANO} = 2\pi v^2 f_S(\beta_S,n),
    \label{eq:muANO}
\end{equation}
and gives rise to a magnetic flux quantized by the winding number $n$ as $\Phi_B = 4\pi n/g$. 
In terms of the profiles, the function $f_S(\beta_S,n)$ reads ($\tilde \rho = m_Z \rho$)
\begin{equation}
    f_S(\beta_S,n) = \int_{0}^{\infty}\tilde\rho\,d\tilde\rho \left[ \left(\frac{df}{d\tilde\rho}\right)^{2} + \frac{n^2}{\tilde\rho^2}\left(\zeta-1\right)^2 f^2 + \frac{n^2}{\tilde\rho^2}\left(\frac{d\zeta}{d\tilde\rho}\right)^2 + \frac{\beta_S}{4}\left(f^2 - 1\right)^2  \right].
    \label{Numerical function string tension} 
\end{equation}
The classical (in)stability and the fate of the ANO strings within the full $SU(2)$ model of Eq. \eqref{Lagrangian full theory OWN model} is the main focus of this work.

\paragraph{Fundamental parameters} 
In view of later computations, it is useful to introduce a set of four fundamental dimensionless parameters defined as the ratio of masses:
\begin{align}
    \beta_S &= \left(\frac{m_{h_1}}{m_Z}\right)^2 = \frac{8\lambda}{g^2}
 && \eta = \left(\frac{m_W}{m_Z}\right)^2 = \frac{2 V^2}{v^2} \nonumber \\
    \alpha &= \left(\frac{m_{h_2}}{m_Z}\right)^2 = \frac{2\gamma V^2}{(gv)^2}
 && \beta_M = \left(\frac{m_{\phi^3}}{m_W}\right)^2 = \frac{8\tilde{\lambda}}{g^2}
    \label{Fundamental parameters definition}
\end{align}
The parameter $\beta_S$ relates to the doublet dynamics and controls the string tension. The value of $\eta$ sets the hierarchy between the heavy $W$-gauge bosons, and the lighter $Z$-boson. $\alpha$ gives the strength of the portal term in the potential. Finally, $\beta_M$ is connected to the dynamics of the adjoint triplet and enters the monopole mass function.

\section{String solutions: tracking their instability}\label{sec:string_core}

As mentioned previously, the ANO strings of Eq. \eqref{EqANOStringAnsatz} are not topological when embedded into the full $SU(2)$ theory, and the winding number $n$ only mimics what would be a topological charge in the low-energy $U(1)\to 1$ theory. Their non-topological nature therefore does not guarantee their stability, which can only be achieved dynamically by a right counterbalance of potential, gradient and magnetic energy in the string core. 
Just as in the case of the semi-local string and the electroweak string~\cite{Achucarro:1999it}, the classical stability must be investigated as a function of the fundamental parameters $(\beta_S, \eta, \alpha, \beta_M )$ listed in \eqref{Fundamental parameters definition}. 

\subsection{Brief review on Ref.~\cite{Blasi:2026iyq}}
In our previous work \cite{Blasi:2026iyq}, the classical stability of the ANO string was studied in full detail. Our results showed that the string solution in \eqref{EqANOStringAnsatz} can be classically unstable to small fluctuations $\delta \Psi$ of the fields $\delta\Psi \equiv (\delta h, \delta h^\dagger, \delta \phi^a, \delta A_\mu^a)$. 

In particular, we found that the fluctuation matrix operator decouples in three different sectors in which the dependence on the ($\beta_S, \alpha, \eta, \beta_M$) parameters simplifies.
The $\beta_M$ dependence appeared only in a sector containing fluctuations of $\delta\phi^3$, which is always stable. The second sector is the abelian sector involving $(\delta h_1, \delta h_1^\dagger, \delta A^3_\mu)$ with a $\beta_S$ dependence only. This sector contains the usual instabilities of the ANO string for larger winding numbers $n>1$ (we refer to \cite{Goodband_1995} for details on its stability analysis). 
Finally, the third sector couples the perturbations in $(\delta h_2, \delta\phi^-, \delta A^-_\mu)$ and is the one relevant for the novel instability of the ANO string. This sector contains only a dependence on $(\beta_S,\alpha, \eta)$. After determining numerically the frequencies $\omega^2$ of small perturbations in this third sector, it was found that instabilities arise in roughly two regimes: (i) when decreasing the portal value through $\alpha$, and (ii) when decreasing the hierarchy of the two symmetry breaking scales $V$ and $v$ via $\eta$.

Our analysis however, could not predict the outcome of the unstable string configuration once it is perturbed. Indeed, addressing this question demands a beyond-linear-order analysis, and requires a full time-evolution of the initial perturbed string on the lattice. 

In order to give a first answer and gain intuition over this dynamics, we considered a simplified (global) version of the model in \eqref{Lagrangian full theory OWN model} by setting the gauge coupling $g$ to zero and removing all the gauge fields $A_\mu^a$. In doing so, we showed first evidence for the two different outcomes following the string instability:
\begin{enumerate}
    \item Complete unwinding (melting)\,\footnote{By unwinding we here refer to the process by which all the non-trivial energy components of the string approach the vacuum configuration, so that no defect remains in the final state. This is a dynamically distinct process with respect to the cancellation of the winding number $n$ during e.g. a collision of a $n=1$ string and an anti-string $n=-1$.} of the string as monitored by its tension converging to zero with time, $\mu(t)\to0$. We found that this unwinding processes occurs typically in the regimes of instability where the hierarchy $\eta$ is small, even though the actual value depends on $\beta_S$.
    \item The string converges to a different non-trivial configuration that results in a lower, but \textit{non-zero}, value of its tension: $\mu(t_\text{final})<\mu(t=0)$. We found that such solutions correspond to the condensation of the initially zero component $h_2$ of the fundamental scalar doublet $h$, which does not enter the standard ANO  ansatz \eqref{EqANOStringAnsatz}. This final configuration also turned out to be a stable solution of the equations of motion. This second outcome was mostly found when the portal strength $\alpha$ is small compared to the string tension parameter $\beta_S$.
\end{enumerate}
These two different outcomes were identified in the global version of the $SU(2)$ theory, for which the presence of the now true Goldstone bosons $\delta\phi^\pm$ made the unwinding a global, long-range, process which needed the presence of the boundaries of the box to make the full unwinding happen. Nevertheless, in Ref.\,\cite{Blasi:2026iyq} we argued that this behavior, in particular the existence of stable cores, would be transported in the full gauge theory, as gauging would remove the massless Goldstones thus making it more difficult for the string to fully dissipate. In the following, we numerically demonstrate that these qualitative conclusions survive in the fully gauged $SU(2)$ theory of \eqref{Lagrangian full theory OWN model}. 

\subsection{Fate of the unstable ANO strings}\label{Sec:FateOfANO}

Turning to the classical instability driven by the fluctuations $\delta\Psi \equiv (\delta h_2, \delta\phi^-, \delta A_\mu^-)$, we aim to explore its outcome numerically.
Our method is as follows: after fixing a set of values for $\beta_S$, $\alpha$ and $\eta$ (we always keep $\beta_M = 1$ constant), we first compute the standard ANO string background as a function of $\beta_S$ through the equations of motion in \eqref{EOM Full own model in A} with the ansatz in \eqref{EqANOStringAnsatz}. We denote this background by $\bar{\Psi}(\beta_S)$. 

With the methodology developed in \cite{Blasi:2026iyq}, this is followed by a computation of the (normalised) eigenfunction $\delta\Psi$ along the direction with the smallest eigenvalue (which is negative for the region of classical instability). We then start from a perturbed configuration given by
\begin{equation}
    \Psi(t=0, \mathbf{r};\beta_S, \alpha,  \eta) = \bar{\Psi}(\mathbf{r}; \beta_S) + \epsilon \, \delta\Psi(\mathbf{r};\beta_S, \alpha, \eta),    \label{eq:InitialPerturbedString}
\end{equation}
for $\mathbf{r}=(x,y)$ and evolve it in time. Note that here $\Psi \equiv (h, h^\dagger, \phi^a, A_\mu^a)$ denotes all ten fields. Due to the translational symmetry along $z$ for straight strings, it is sufficient to perform the time evolution in the perpendicular $(x,y)$-plane, thus regarding the cosmic string effectively as a vortex. The factor $\epsilon \ll1$ ensures that the unstable direction is introduced as a small perturbation, and we set it to $\epsilon=0.01$ for concreteness.

Given these initial conditions, we then have to perform a time evolution taking into account the full non-linear equations of motion.
The challenge for time-evolving the initial condition \eqref{eq:InitialPerturbedString} in the full theory beyond the linear order lies in the presence of the non-abelian gauge fields $A_\mu^a$, which are turned on while the perturbation grows. A proper numerical implementation thus requires to employ the methods of lattice gauge theory that can maintain the $SU(2)$ gauge invariance on the lattice.
Our implementation follows the standard treatment, and we refer the reader to Appendix \ref{AppendixNumericalMethods} for details, including the application to semi-local and electroweak strings\,\footnote{The Appendix contains the discretisation of the gauge-invariant action via a Wilson action for both $SU(2)$ and $SU(2)\times U(1)_Y$, the staggered leapfrog time integrator, implementation of numerical friction, the explicit form of the initial conditions, the Gauss constraints together with energy conservation in the absence of friction and finally the considered boundary conditions.}.  
Our numerical time evolution will make use of a second-order time integrator to capture outgoing waves of radiation (see Section \ref{sec:dissipation_meta} for an explicit example). 

In order to understand the late-time fate of the perturbed ANO string, we include a numerical friction term proportional to a friction coefficient $D$ in all ten equations of motion \eqref{EOM Full own model in h}-\eqref{EOM Full own model in A} (see Appendix \ref{Sec:Leapfrog}). 
This allows us to turn friction off, $D=0$, and let the string evolve while conserving energy via outgoing radiation, or to set a small friction term with $D\neq 0$. The latter setting is useful to let the perturbed string relax into another (local) minimum of the energy functional by damping all outgoing radiations thus diminishing the field kinetic energy. 
In practice, this friction implementation corresponds to the case of a simple relaxation method (where effectively $D\to\infty$) and is the most adequate to finding other minima. Accordingly, we have obtained the same outcomes by turning the numerical implementation to that of an actual relaxation method by removing the second-order time derivatives. When searching for other classically stable string configurations we take $D=0.8$ (the same results were found for larger $D$). For studying the decay dynamics, we instead employ both the frictionless case and the friction case $D=0.8$ in units of $m_Z$.  

\medskip
With this numerical procedure at hand, for a set of points ($\beta_S, \alpha, \eta$) in parameter space we can track the evolution of the string tension in time. Its full expression goes beyond the one for the ANO string presented in \eqref{eq:muANO} as we need to allow for the non-trivial profiles for the triplet and $A^\pm$ fields. It reads:
\begin{equation}
\begin{split}
    \mu(t) = \int dx dy \Bigg[  \frac{1}{2}\left( \Pi_\phi^a \Pi_\phi^a + (D_i\phi)^a (D^i\phi)^a\right) &+ \left( \Pi_h^\dagger \Pi_h + (D_ih)^\dagger (D_i h) \right) \\[-4pt]
    & + \frac{1}{2}\left( E_i^{a} E^{a}_i + B_i^aB_i^a \right) + V(\phi, h) \Bigg],
\end{split}
\label{GeneralTensionString}
\end{equation}
where we made use of the temporal gauge $A_0^a=0$ (see Appendix \ref{AppendixNumericalMethods}). In this gauge, $\Pi_\phi^a = \dot{\phi}^a$ is the conjugate momentum of $\phi^a$ and $\Pi_h = \dot{h}^\dagger$ the one of $h$, while $\Pi_A^{a, i} = F^a_{0i} \equiv E_i^a$ and $B_i^a = -\frac{1}{2}\epsilon_{ijk}F_{jk}^a$ are the non-abelian electric and magnetic fields, respectively. 

\begin{figure}
    \centering
    \includegraphics[width=15cm]{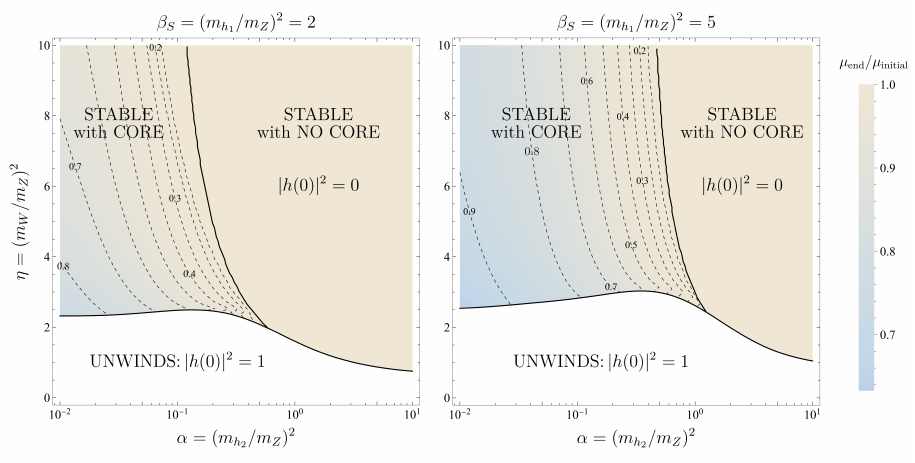}
    \caption{Outcome of the perturbed string time evolution in terms of the ratio of the initial and final string tension. We identify three different regimes: \textbf{1}. the ANO string remains stable ($F=1$) such that $|h(0)|^2$ remains 0; \textbf{2}. a condensate develops in the core for $h_2$ such that $|h(0)|^2\in (0, 1)$ with a lower tension $F\in(0, 1)$, as denoted by the dashed contour lines; \textbf{3}. the tension vanishes at late times, indicating that the string has completely dissipated. The separatrix between the stable regime with and without a core corresponds to the linear stability delimitation found in \cite{Blasi:2026iyq}.
    }
    \label{MoneyPlot}
\end{figure}

\paragraph{Tension evolution results} By tracking the final tension $\mu(t_\text{final}\to \infty)$ and comparing it to its initial value $\mu(t=0)$, we find a clear separation between three regimes in parameter space, as shown in Figure \ref{MoneyPlot} for $\beta_S=2$ (left) and $\beta_S=5$ (right), where we fixed $\beta_M=1$. More specifically, defining 
\begin{equation}
F\equiv \mu(t\to\infty)/\mu(t=0),
\end{equation}
we find the following three regions\footnote{We have checked that the unwinding separatrix does not strongly depend on the choice of $\beta_M=1$.}:
\begin{enumerate}
    \item A region of stability characterized by $F=1$. Here, the ANO string \eqref{EqANOStringAnsatz} is stable to perturbations and damps the initial fluctuations. The fundamental scalar remains $0$ at the string core: $|h(0)|^2=0$. This region coincides with the one identified in\,\cite{Blasi:2026iyq} via the spectrum of fluctuations.
    \item A region where $F\in(0, 1)$ and the initial string tension has been lowered. Here the string readjusts its profile into a new configuration beyond the ANO ansatz \eqref{EqANOStringAnsatz} that is classically stable (thus also a local minimum of the energy functional). We find that in this regime the gradient and potential energy has been lowered by an amount depending on $\alpha$ by the formation of a condensate in $h_2$ around the core, and, through the portal coupling, in a small change in $\phi^3$ around the origin. We refer to these types of configurations as \textbf{core string solutions}.
    \item A region where the string tension has completely vanished at the end of the time evolution, $F=0$, corresponding to a string that has dissipated entirely. We refer to this type of evolution as the \textbf{unwinding} or \textbf{dissipation of the string}.
\end{enumerate}

We note that the regimes 2 and 3 roughly correspond to a classical instability where, in the gauge choice of\,\cite{Blasi:2026iyq}, the perturbation $\delta h_2$ and $\delta A_\pm$ dominate, respectively (see also Figure 5 in \cite{Blasi:2026iyq}). This suggests two different evolutions for the perturbations, as we shall see below. 
To highlight the dynamics of the core development, or the actual unwinding mechanism of the string, we select two benchmark points corresponding to these two different cases and study them in details separately. The benchmarks are presented in Table \ref{tab:benchmarkPoints}. 
\begin{table}
    \centering
    \begin{tabular}{l|ccc|c}
        \toprule
        Instability outcome & $\beta_S$ & $\alpha$ & $\eta$ & $\mu(t = \infty) / \mu(t=0)$\\
        \midrule
        Core formation  & 5 & 0.1 & 6 & 0.88 \\
        Full unwinding  & 5 & 0.1 & 1 & 0 \\
        \bottomrule
    \end{tabular}
    \caption{Values of the two considered benchmark points. We fix $\beta_M=1$ for both cases. The tension of the unperturbed $\beta_S=5$ string at $t=0$ equals $\mu(t=0)\approx8.79\, v^2$.}
    \label{tab:benchmarkPoints}
\end{table}
The core-condensed string is discussed in Subsection \ref{sec:stringcore}, while we dedicate a separate section (Section \ref{sec:dissipation_meta}) to the presentation of the dynamics of the string unwinding.

\subsection{Formation of a condensate at the string core}\label{sec:stringcore}

We here consider the first benchmark in Table \ref{tab:benchmarkPoints} leading to a core solution, and show how the string evolves following the instability. An intuitive understanding for the formation of the core in the low-energy effective theory is presented in Appendix \ref{app:coreEFT}.

\begin{figure}
    \centering
    \includegraphics[width=15cm]{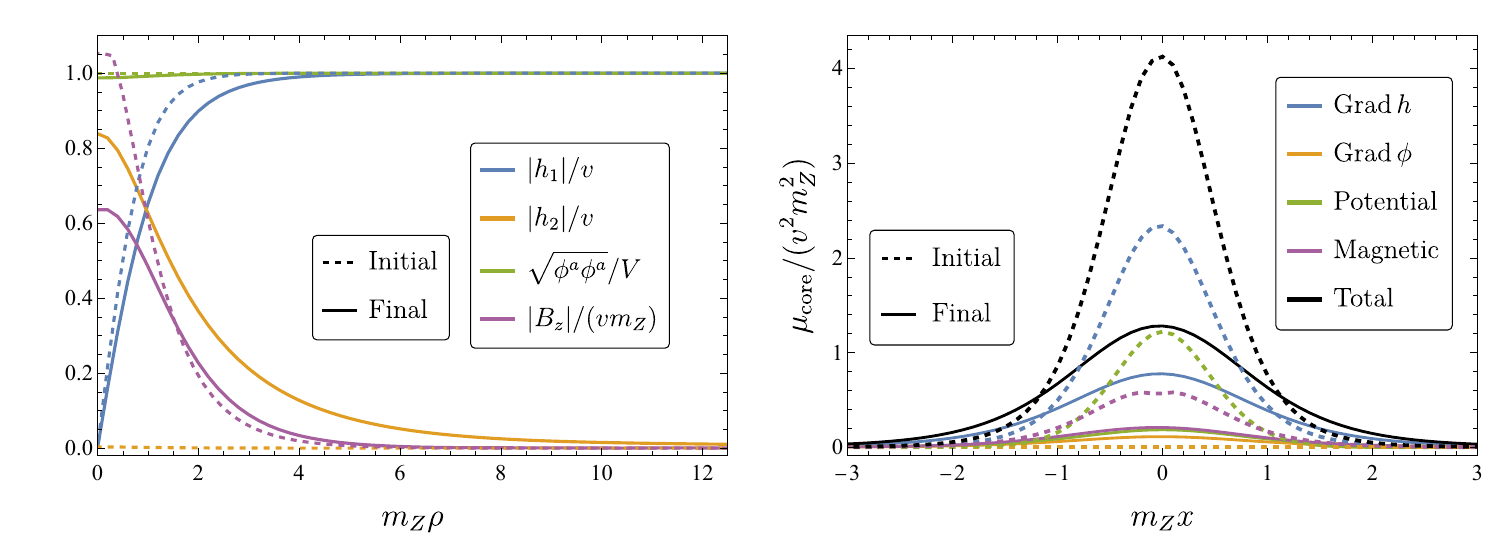}
    \caption{\textbf{Left:} Profiles of the final core solution, where a condensate of $h_2$ has developed at the origin, thus making the gauge-invariant combination $|h_1|^2+|h_2|^2$ closer to $v^2$ in the core. This is also accompanied by a small modification in the adjoint sector $\phi^a\phi^a$. \textbf{Right:} the corresponding $h$ and $\phi$ gradient, potential and magnetic energy densities. The dashed lines correspond to the same energy densities of the unperturbed ANO string.
    }
    \label{FigCoredSolutionBenchmark}
\end{figure}

\paragraph{Modified string profiles} For the model parameter space where the string tension evolves to a lower non-zero value, we observe a domination of the $\delta h_2$ component of $\delta\Psi$ in the $L_2$-norm of the fluctuation operator eigenvector (see \cite{Blasi:2026iyq} for more details on the eigenvector decomposition). The evolution shows an initial growth of $\delta h_2$ while the other perturbations remain relatively small, which eventually settles to a value $0 < |h_2(0)| <v$ in the core of the string. The resulting profile is shown in the left panel of Fig.\,\ref{FigCoredSolutionBenchmark}. As it turns out, this string configuration remains stable against small fluctuations, thus establishing the existence of a new, stationary, local minimum of the tension functional in  \eqref{GeneralTensionString}. 

Via the portal term in the potential, the growth of the $\delta h_2$ fluctuation is accompanied by a deformation in the adjoint scalar sector: $\phi^3 = V P(\rho)$ with $P(\rho)$ a near-constant function which develops a small dent in the core. This can be seen via the gauge-invariant combination $\phi^a\phi^a$. In the same left panel of Fig.\,\ref{FigCoredSolutionBenchmark}, we also show the profiles of the unperturbed ANO string with dashed lines for comparison. With this, we observe that the cored solution is supplemented by a smaller magnetic field $B_z=\sqrt{B_z^aB_z^a}$ in the core. 

The various gauge-invariant energy density components of the final core solution are given in the right panel of Fig.\,\ref{FigCoredSolutionBenchmark}. The dashed lines correspond to the energy densities of the initial, unperturbed ANO string. Clearly, the new core string configuration corresponds to one of lower energy. In particular, the growth of $\delta h_2$ gives rise to a decrease in the $h$ gradient, potential and magnetic energy, at the expense of a tiny increase in the gradient energy in the $\phi$ sector. Notice also that electric fields can be generated as well but only as a transient, and spread out as radiation. They are in fact absent in the final, stable string configuration with a core, and are not shown in Fig.\,\ref{FigCoredSolutionBenchmark}.

\paragraph{Implication for PTAs} 
The existence of the core solution has direct implications for the metastable string interpretation of the recent PTA and NANOGrav signal\, \cite{NANOGrav:2023hvm}.
Once formed, the network of strings emits gravitational waves through the continuous formation of string loops. In the case of metastable strings, such as those of Section \ref{Section SU2U1 model definition}, the strings have a finite lifetime due to the quantum nucleation of monopoles along their segments. Computations of this decay rate $\Gamma_d$ per unit time per unit length have been worked out in \cite{Chitose:2023dam, Tranchedone:2026lav, Domcke:2026xza}, but can be approximated \cite{Preskill:1992ck,Leblond:2009fq} in the thin-string limit $\eta \gg1$ with:
\begin{equation}
\label{eq:thin_wall}
    \Gamma_d = \frac{\mu}{2\pi}\text{e}^{-\pi\kappa}, \qquad \kappa \equiv \frac{m^2}{\mu},
\end{equation}
where $m$ is the mass of the monopole and $\mu$ is the tension of the string given in Eq. \eqref{eq:muANO}. 
In particular, a fit to the PTA data suggests a preferred value of the decay parameter $\sqrt{\kappa}\sim 8$ for the signal to be explained by metastable strings \cite{Buchmuller:2023aus}.

In terms of the fundamental parameters in Eq. \eqref{Fundamental parameters definition}, $\kappa$ can be rewritten as:
\begin{equation}
    \kappa = \frac{m^2}{\mu} = \frac{4\pi}{g^2}\frac{f_M^2(\beta_M)}{f_S(\beta_S)} \eta,
    \label{Eq kappa in function of params}
\end{equation}
assuming the ANO string is a stable configuration. $f_M(\beta_M)$ is a $\mathcal{O}(1)$ dimensionless function of the monopole profiles with $f_M(\beta_M=1)\approx1.2$. This expression however is not applicable when the ANO string is classically unstable.
In particular, there are two differences that may alter the value of the decay rate in this regimes. First, the core tension $\mu(t=\infty)$ of the cored string solution is smaller (for the considered benchmark of Table \ref{tab:benchmarkPoints} the tension is $88\%$ of its original value), and no longer depends only on $\beta_S$ but now also on $\alpha$ and $\eta$. Second, the core solution is different than the ANO string ansatz, and therefore the classical Euclidean bounce path is altered. Both these observations suggest that the tunneling action will differ, thus affecting the decay rate with respect to the ANO string. 

\begin{figure}
    \centering
    \includegraphics[width=10cm]{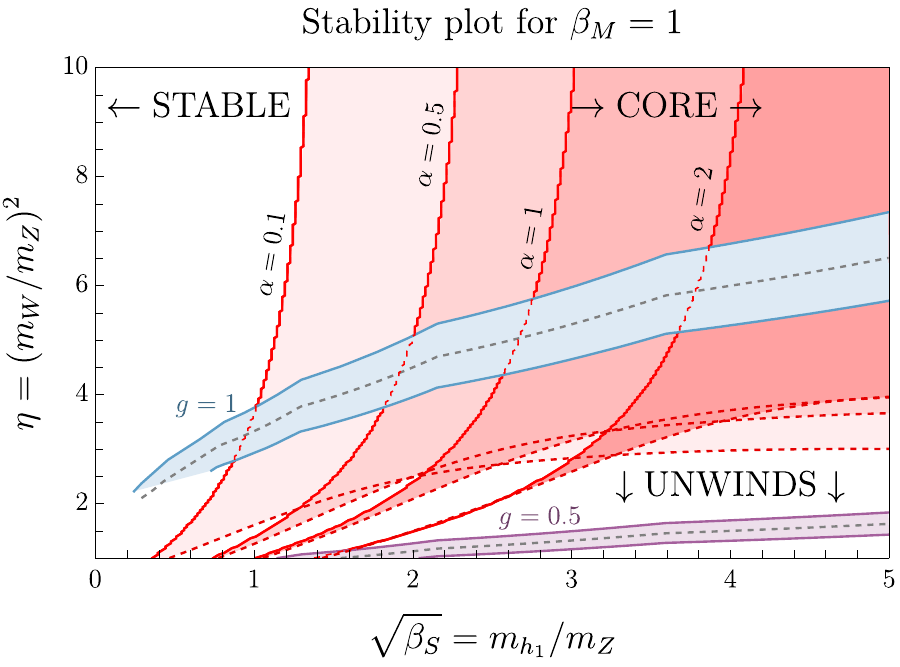}
    \caption{Different outcomes of the perturbed string for $\beta_M=1$ as a function of $\sqrt{\beta_S}$ and $\eta$ for various values of $\alpha$: stable ANO string, core formation (red regions), and full dissipation. The blue band highlights the preferred NANOGrav region in which $\sqrt{\kappa}\in[7.5, 8.5]$ for $g=1$, whereas the purple band has $g=0.5$. The separatrixes between the stable and core regimes correspond to the linear stability boundaries found in \cite{Blasi:2026iyq}.
    }
    \label{fig:MoneyPlotPTA}
\end{figure}

To illustrate when the classical instability can affect the metastable string interpretation of the PTA signal, we present a parameter scan in the $(\sqrt{\beta_S}, \eta)$-plane for several values of $\alpha$ in Figure \ref{fig:MoneyPlotPTA} with $\beta_M=1$ fixed. In this Figure, we highlight the regimes where the ANO string is stable (on the left of the solid red curves), where the ANO string is unstable but forms a core (the red regimes), and where the string unwinds (below the dashed red delimitations). On top of these, we also plot the NANOGrav band of $\sqrt{\kappa}\in[7.5, 8.5]$ with $g=1$ (in blue) and $g=0.5$ (purple). For simplicity, we plotted it according to Eq. \eqref{Eq kappa in function of params}, assuming a ANO string tension. As we can see, for a value of $g=1$, the NANOGrav band passes through either the regions of stable ANO string, or through the regions where the string develops a core. This indicates that a metastable string interpretation remains possible, but motivates to revisit the bounce computations done in \cite{Chitose:2023dam, Tranchedone:2026lav, Domcke:2026xza} to also accommodate the tunneling starting from a cored solution. 

On the other hand, decreasing the value of the coupling to $g=0.5$ shifts the NANOGrav band towards the regime where the strings unwind. In this case the network dissolves without significant gravitational-wave emission, and can no longer explain the NANOGrav signal\,\footnote{The NANOGrav band may of course intersect the region of classically stable/cored strings for larger values of $\alpha$ and $\sqrt{\beta_S}$ beyond the parameter space shown in Figure\,\ref{fig:MoneyPlotPTA}.}.

\section{Classical dissipation of metastable $SU(2)$ strings}\label{sec:dissipation_meta}
In this section, we study the second benchmark of Table \ref{tab:benchmarkPoints} and discuss the dissipation mechanism of a classically unstable string, where a core never forms and the string vanishes completely following the instability. 

\begin{figure}[t!]
    \centering
    \includegraphics[width=15cm]{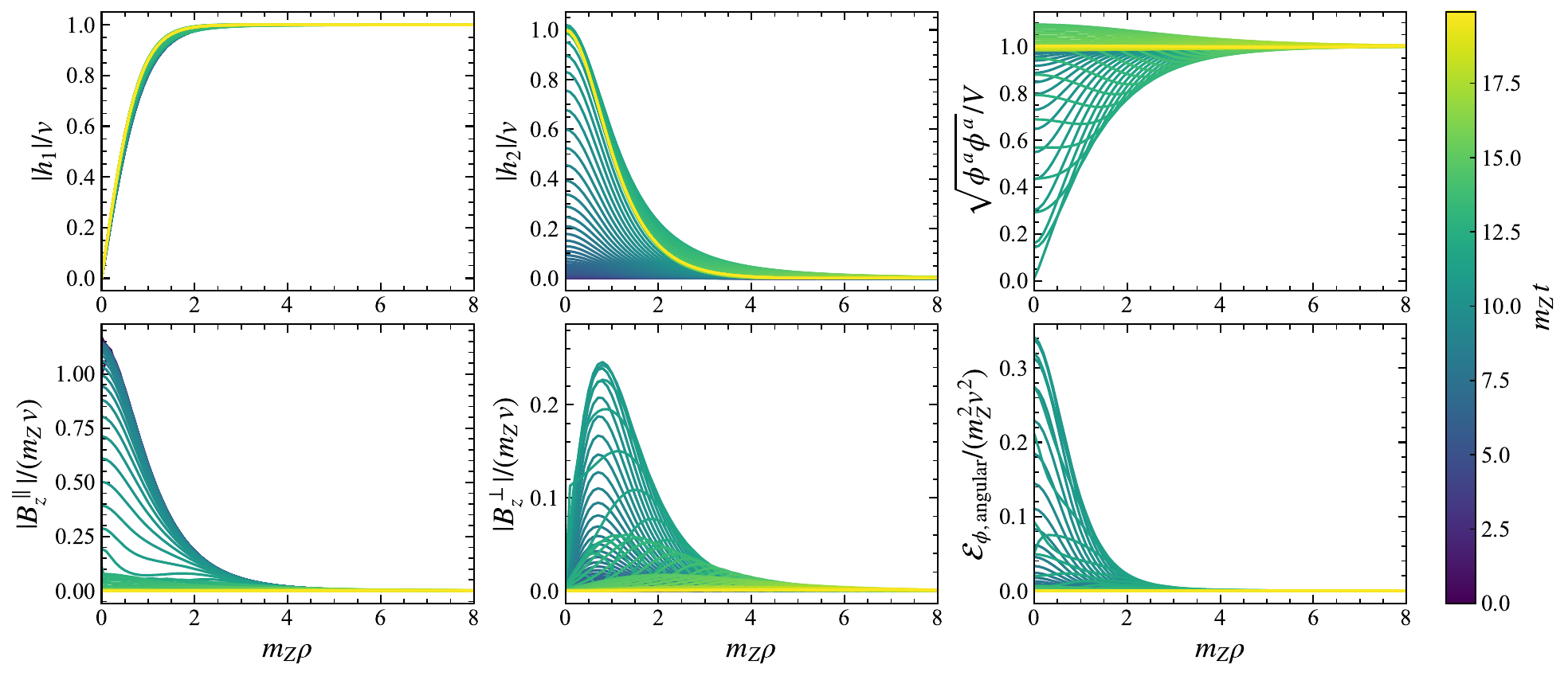}
    \caption{Unwinding of the unstable benchmark configuration in Table \ref{tab:benchmarkPoints}. From left to right: the gauge-dependent profiles $h_1$ and $h_2$ as a function of time, the gauge-invariant adjoint condensate amplitude $\sqrt{\phi^a\phi^a}$, the magnetic field $B_z^\parallel$ projected along the $U(1)$ direction, the magnetic field component $B_z^\perp$ due to the off-diagonal $SU(2)$ gauge fields  and the angular part of the adjoint gradient energy density $\mathcal{E}_{\phi,\text{angular}}$ in Eq. \eqref{eq:GradientEnergyDensityAdjoint} suggesting the development of a $A^\pm$ condensate.
     }
    \label{FigUnwindingMetastableString}
\end{figure}

\begin{figure}[t!]
    \centering
    \includegraphics[width=10cm]{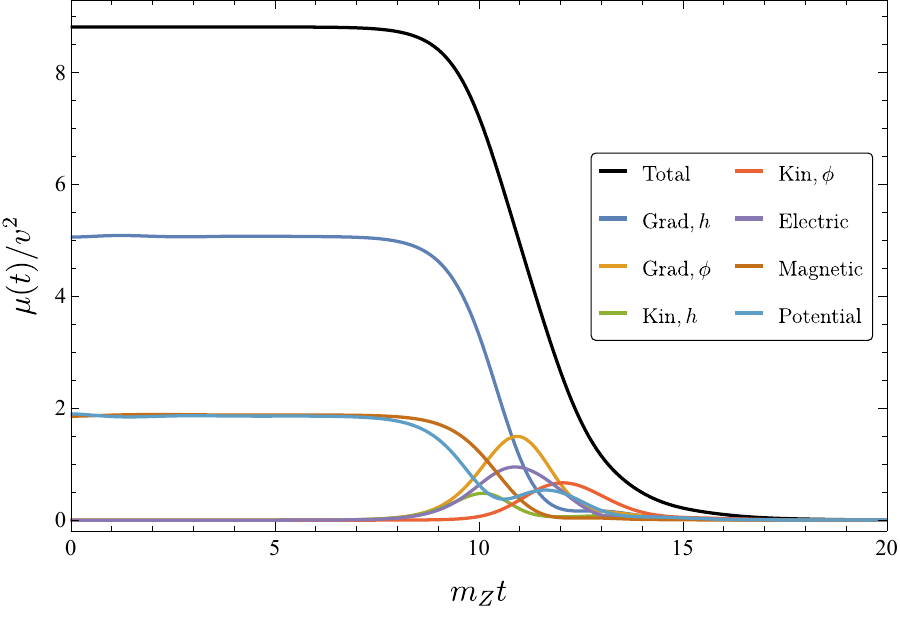}
    \caption{Time evolution of the string tension $\mu(t)$ in Eq. \eqref{GeneralTensionString} for the unwinding benchmark of Table \ref{tab:benchmarkPoints} together with its various energy components (gradients, kinetic, magnetic and potential). To show the final convergence to the vacuum, $\mu(t\to\infty)= 0$, we used a friction of $D=0.8$.}
    \label{FigEDensityUnwindingString}
\end{figure}

The results of the time evolution for the dissipating benchmark are shown in Figure \ref{FigUnwindingMetastableString}. The corresponding evolution of the string tension as well as its different components are shown in Figure \ref{FigEDensityUnwindingString}. In particular, we observe that the initially localized energy in the core spreads outwards and is damped by the friction term such that $\mu(t\to\infty)=0$. We thus conclude that this unstable benchmark completely unwinds. 

We now describe the decay mechanism leading to the unwinding and subsequent dissipation of the string. For this purpose, it is useful to introduce the following gauge-invariant magnetic observables:
\begin{equation}
    B_z = \sqrt{B_z^a B_z^a}, \qquad B_z^\parallel = \hat{\phi}^a B_z^a, \qquad
    B_z^\perp = \sqrt{B_z^2 - (B_z^\parallel)^2},
\end{equation}
where $B_z^a = F_{xy}^a$ and $\hat{\phi}^a = \phi^a/|\phi|$, with $|\phi| = \sqrt{\phi^a\phi^a}$. Here, $B_z$ denotes the total amplitude of the magnetic field,
while $B_z^\parallel$ denotes its projection along the $U(1)$ direction selected by the adjoint. This interpretation becomes manifest in the gauge in which $\phi^a = (0,0,|\phi|)$, such that $B_z^\parallel = B_z^3$. Conversely, $B_z^\perp$ characterizes the magnetic field
strength in the off-diagonal directions associated with the massive charged gauge bosons of $SU(2)$. The profiles of these observables can be seen in
Figure~\ref{FigUnwindingMetastableString}.

During the unwinding process, we observe that the initial perturbation leads to the growth of $|h_2|$, followed by a progressive dissipation of the magnetic field $B_z^\parallel$ from $m_Z t \sim 8$ onward.
This is accompanied to a steep decrease in the fundamental Higgs gradient energy, the magnetic energy and the potential
energy, as well as a reduction of the string tension. Shortly afterwards, around $m_Z t \sim 11$ (see Figure \ref{FigEDensityUnwindingString}), we observe a sudden increase in the electric energy, together with a transient excitation of the off-diagonal magnetic field
$B_z^\perp$ and a peak in the adjoint scalar gradient energy.

As we now explain, this stage of the unwinding process is associated with the formation of a condensate of charged gauge fields $A^\pm$.
To characterize this phenomenon, we introduce the gauge-invariant quantity
\begin{equation}
    \mathcal{W}^2(t,\mathbf{x}) \equiv
    \frac{1}{g^2}\sum_{a,i}
    (D_i\hat{\phi})^a(D_i\hat{\phi})^a.
    \label{W2QuanitityGaugeInvariant}
\end{equation}
In the gauge where $\hat{\phi}^a=(0,0,1)$, this quantity reduces to $\mathcal{W}^2 = 2\sum_i |A_i^+|^2$,
and therefore provides a gauge-invariant measure of the local amplitude of the charged gauge fields, wherever $|\phi|\neq 0$. We subsequently refer to such a localized classical configuration as a $A^\pm$ or $W^\pm$ condensate in analogies to the electroweak string. 

However, as can be seen from the third panel of Figure \ref{FigUnwindingMetastableString}, during the unwinding we find an instantaneous moment in time in which $|\phi|=0$, such that monitoring $\mathcal{W}^2(t)$ is not always well-defined. To circumvent this, we note that the gradient energy of the adjoint $\phi$ sector can be split in a radial and angular component via:
\begin{equation}
    \mathcal{E}_{\phi,\text{grad} } = \frac{1}{2} (D_i\phi)^a (D_i \phi)^a = \underbrace{\frac{1}{2} \left( \partial_i|\phi| \right)^2}_{\mathcal{E}_{\phi,\text{radial}}} + \underbrace{\frac{g^2}{2}|\phi|^2\mathcal{W}^2}_{\mathcal{E}_{\phi, \text{angular}}}
    \label{eq:GradientEnergyDensityAdjoint}
\end{equation}
which follows from writing $\phi^a=|\phi|\hat{\phi}^a$. Therefore, the condensate $\mathcal{W}^2$ enters the angular part of the adjoint gradient energy, thus meaning that a non-zero $\mathcal{W}^2$ is paired with a non-zero (angular) adjoint gradient energy.
In addition, the angular gradient energy density $\mathcal{E}_{\phi,\text{angular}}$ is well-defined at all times: we thus monitor this quantity to detect the presence of a $A^\pm$ condensate in a gauge-invariant way. 

Notably, our numerical simulations reveal that $\mathcal{E}_{\phi,\text{angular}}$ also peaks around the core at $m_Z t \sim 11$ (see last panel of Figure \ref{FigUnwindingMetastableString}), indicating the formation of a $W^\pm$ condensate during the unwinding
process. The formation of this $W^\pm$ condensate, together with the simultaneous evolution of the scalar fields,
suggests that the non-Abelian gauge sector plays an important role in the unwinding of the string. To better understand
the result of this condensate, we now investigate the nature of the final field configuration.

\paragraph{Gauge-equivalence to the vacuum} 
As the initial perturbation grows, the charged gauge fields $A^\pm$, which are predominantly involved in the unstable mode, develop a condensate around the string core. Simultaneously, the lower doublet component $h_2$ grows, progressively filling the string core and eventually restoring the vacuum expectation value of the fundamental Higgs field such that $|h|^2 = |h_1|^2 + |h_2|^2 = v^2$ everywhere. This stage of the unwinding is accompanied to a decrease in the potential and Higgs gradient energies. 

The fact that $|h|^2=v^2$ everywhere in the final configuration implies that the following element
\begin{equation}
    \Omega_h \equiv \frac{1}{v} \begin{pmatrix}
        h_2 & -h_1 \\
        h_1^\dagger & h_2^\dagger
    \end{pmatrix}  \in SU(2) \iff \det\Omega_h= \left(|h_1|^2 + |h_2|^2\right)/v^2 = 1
    \label{SU2GaugeTransformation}
\end{equation}
defines a gauge transformation in the full $SU(2)$ group. Applying this gauge transformation to the final numerical profiles via
\begin{alignat}{2}
    h               &\to h'      &&= \Omega_h h, \\
    \phi = \phi^aT^a &\to \phi'   &&= \Omega_h \phi \,\Omega_h^\dagger, \\
    A_\mu = A_\mu^a T^a &\to A_\mu' &&= \Omega_h \left(A_\mu + \frac{i}{g}\partial_\mu \right) \Omega_h^\dagger,
\end{alignat}
we find that the transformed configuration becomes the homogeneous vacuum\footnote{On the lattice, the gauge transformation $\Omega_h$ is applied on the link variables $U_i$ (cfr. Appendix \ref{subsec:SU2toU1onLattice}) and not on the gauge fields. As such, we find that $U_i(n)\to U_i'(n) = \Omega_h(n) U_i(n) \Omega_h^\dagger(n+\hat{\mu}) = \mathbb{1}_2$, a pure gauge.} in which $h'=(0, v)$, $\phi'^a =- V\delta^{3a}$ and ${A'_\mu}^a=0$, up to damped outgoing radiation waves. 

This demonstrates that the unstable string evolves towards a final configuration that is  gauge-equivalent to the homogeneous vacuum.
The development of the $A^\pm$ condensate is essential in this process, as the off-diagonal gauge fields compensate for the spatial variations of the scalar fields, allowing their covariant gradients to vanish, while combining with $A^3$ to form a pure gauge configuration.
This decay mechanism thus relies heavily on the non-abelian gauged nature of the theory. Interestingly, we find that the local unwinding via the $A^\pm$-condensation also occurs for the dissipation of the electroweak string, to which Section \ref{sec:dissipation_ew} is devoted.

Finally, we observe that this dissipation is very different to the unwinding of strings in a global $SU(2)$ theory, such as the semi-local string setup where the string dissolves via a continuous broadening/opening of the profiles in the core. We refer to Appendix \ref{Appendix:UnwindingGlobalStrings} for ample details on the global $SU(2)$ case. 

\section{Dissipation of the $n=1$ electroweak $Z$-string}
\label{sec:dissipation_ew}
The decay mechanism of the $SU(2)$ string described in the previous Section is nearly identical to the one occurring in the regions where the electroweak $Z$-string is classically unstable. The electroweak $Z$-string is a string solution embedded in the Glashow-Weinberg-Salam (GWS) $SU(2)\times U(1)_Y$ gauge theory of the SM electroweak sector:
\begin{equation}
    \mathcal{L} = (D_\mu H)^\dagger (D^\mu H) - \frac{1}{4}W_{\mu\nu}^a W^{a \mu \nu} - \frac{1}{4} Y_{\mu\nu}Y^{\mu\nu} - V(H), \qquad V(H) = \lambda\left( H^\dagger H - \frac{v^2}{2} \right)^2
    \label{eq:electroweak_lagrangian}
\end{equation}
where the covariant derivative acts like $D_\mu H = (\partial_\mu - ig W_\mu - ig'/2 Y_\mu) H $ for $W_\mu = W_\mu^aT^a$ (with $T^a = \sigma^a/2$ the $SU(2)$ generators again) and $Y_\mu$ is the abelian hypercharge field. Here, $g$ is the gauge coupling associated to the $SU(2)$ dynamics, and $g'$ to $U(1)_Y$. The non-abelian field strengths $W_{\mu\nu}^a$ are identified in terms of the gauge fields $W_\mu^a$ as in Eq. \eqref{eq:Def_Fmunua}, while the abelian hypercharge field strength is $Y_{\mu\nu} = \partial_\mu Y_\nu - \partial_{\nu} Y_\mu$. The corresponding equations of motion are now given by:
\begin{align}
    D_{\mu}D^{\mu} H &= - 2\lambda\left(H^{\dagger}H - \frac{v^2}{2}\right)H  , \label{eq:EOM_electroweakH}\\
     D_{\nu}W^{a\mu\nu} &=  ig\left( H^{\dagger}T^{a}D^{\mu}H - (D^{\mu}H)^{\dagger}T^{a}H\right), \label{eq:EOM_electroweakW}\\
     \partial_{\nu}Y^{\mu\nu} &= \frac{i}{2}g'\left( H^{\dagger}D^{\mu}H - (D^{\mu}H)^{\dagger}H \right).  \label{eq:EOM_electroweakY}
\end{align}
The GWS theory differs from the previous $SU(2)\to U(1)\to1$ model in the absence of the adjoint scalars (and the portal term in the potential), but it contains (except for the hypercharge field $Y_\mu$) the same non-abelian gauge field content in the $W_\mu^a$ fields. We may thus expect that the decay mechanism of the electroweak string will be similar to the dissipation of the non-topological strings of Section \ref{sec:dissipation_meta}. 

In the GWS theory, the physical fields, i.e. $W^\pm, Z$ and $\gamma$, are identified by the linear combinations of the gauge fields via:
\begin{equation}
    W_\mu^\pm = \frac{1}{\sqrt{2}}(W_\mu^1 \mp iW_\mu^2), \qquad Z_\mu =c_W W_\mu^3 - s_W Y_\mu, \qquad A_\mu = s_WW_\mu^3 + c_W Y_\mu,
\end{equation}
respectively, for $c_W \equiv \cos\theta_W$ and $s_W \equiv \sin\theta_W$, with $\theta_W$ the weak mixing angle. After electroweak symmetry breaking, $SU(2)\times U(1)_Y \to U(1)_\text{EM}$, the Higgs mass, $W$ mass, and $Z$ mass are respectively given by $m_H = \sqrt{2\lambda}\,v$, $m_W = gv/2$, $m_Z = g_Z v/2$, where we introduced $g_Z \equiv \sqrt{g^2 + g'^2}$. The weak mixing angle is then given by $s_W = g'/g_Z$.

\paragraph{Classical stability of the $Z$-string} The electroweak string ansatz can be constructed as an embedding of the ANO-string via 
\begin{equation}
    H = \frac{v}{\sqrt{2}} f(\rho) e^{in\theta} \begin{pmatrix}
        0 \\ 1
    \end{pmatrix}, \qquad Z_\mu = \frac{2n}{g_Z\rho} \zeta(\rho) \delta_{\mu\theta}, \qquad A_\mu = W_\mu^{\pm} = 0,
    \label{EW String ansatz}
\end{equation}
where we denote the Higgs doublet by $H=(H_1, H_2)^T$. This configuration is referred to as the (electroweak) $Z$-string since the gradient energy is confined due to the $Z$-boson\footnote{Note that for the $Z$-string ansatz the string profile belongs to the lower component $H_2$ of the Higgs doublet,
so that the role of $h_1$ in \eqref{EqANOStringAnsatz} is now played by $H_2$.}. The profiles $f(\rho)$ and $\zeta(\rho)$ are the same as those of the ANO string, but now with $\beta_S = (m_H/m_Z)^2 = 8\lambda/g_Z^2$. As is the case with the metastable $SU(2)$ strings previously discussed, the electroweak string is a non-topological embedded defect. It is well-known that the stability of the electroweak string depends only on the dimensionless parameters $\beta_S$ and $\sin^2\theta_W$, and only a small region with $\beta_S\le 1$ and $\sin^2\theta_W>0.9$ allows for classically stable strings, \emph{i.e.} close to the semi-local limit of $\theta_W\to \pi/2$. We refer to 
\cite{Goodband:1995he,James:1992wb,Achucarro:1999it} and to
our previous work \cite{Blasi:2026iyq} for more details.

For the actual SM values, $\sin^2\theta_W \approx 0.23$ and $\sqrt{\beta_S} \approx 1.37$, the electroweak string lies deep inside the unstable region dominated by perturbations aligned with the non-abelian gauge fields $W^\pm_\mu$\,\cite{Goodband:1995he},
and in fact the $W^\pm_\mu$ fields acquire a negative effective mass term in the interior of the core \cite{Perkins:1993qz}. This is also accompanied by scalar condensation in $H_1$. While it has been known for a long time that this instability results in the formation of a $W$-condensate in the core, the exact dynamics and outcome of this condensation have, to our knowledge, never been explicitly studied for the $n=1$ $Z$-string\,\footnote{See also the further discussion for the $n>1$ case.}.

\paragraph{Decay of the $Z$-string via $W$-condensation} 
In the following, we show how the electroweak string in the SM dissolves via $W$-condensation in a way that is very closely related to the metastable $SU(2)$ string discussed previously in Section \ref{sec:dissipation_meta}. 

\begin{figure}[t!]
    \centering
    \includegraphics[width=15cm]{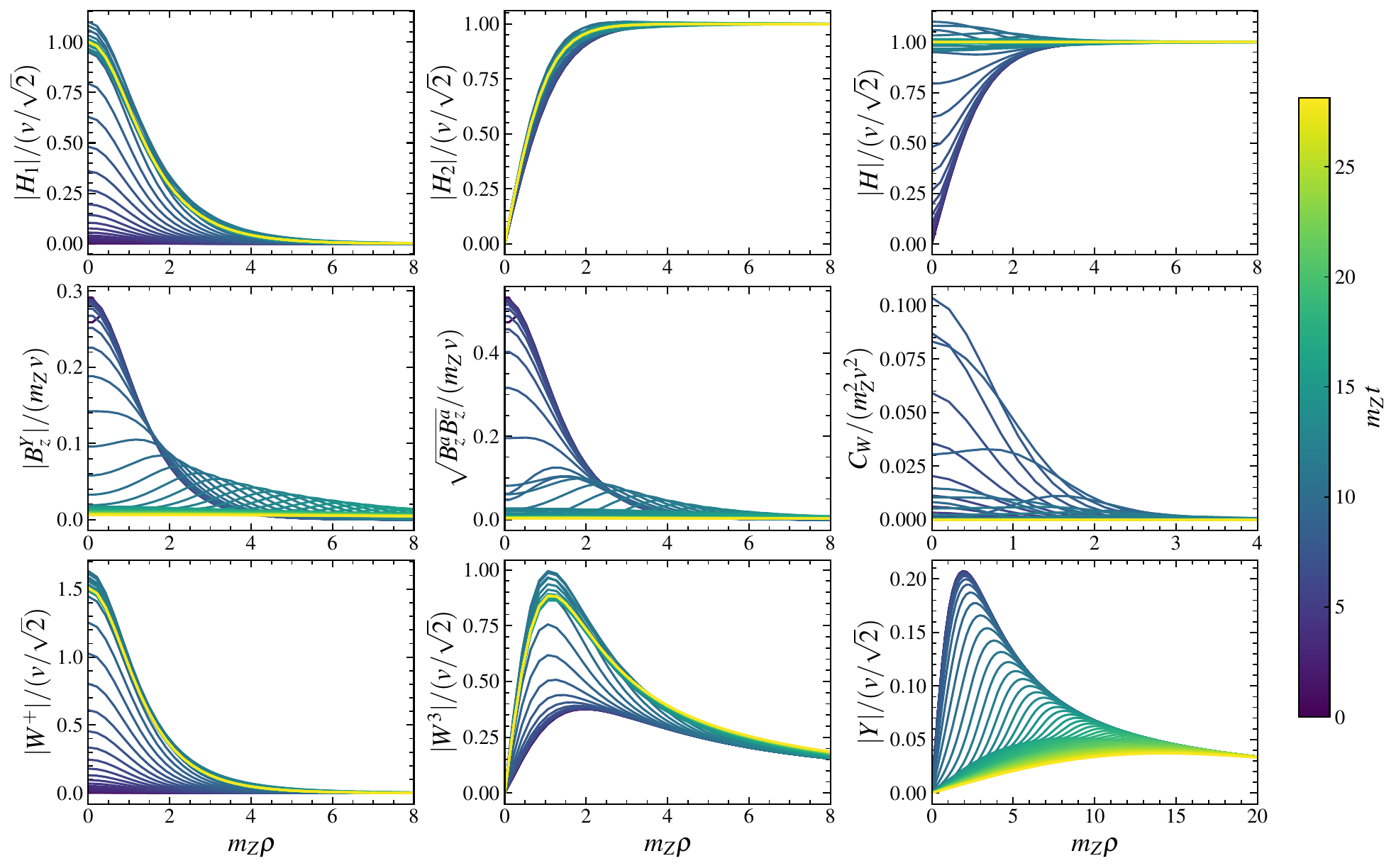}
    \caption{Unwinding the $Z$-string for values of the SM $\sqrt{\beta_S} = 1.37$ and $\sin^2\theta_W = 0.23$. From left to right, top to bottom: the gauge dependent-profiles $H_1$, $H_2$, the doublet modulus $|H|$, the hypercharge magnetic field $B_z^Y$, the total $SU(2)$ magnetic field amplitude, the gauge-invariant $C_W$ combination, and finally the gauge profiles $|W^+|$, $|W^3|$ and $|Y|$.  
    }
    \label{FigUnwindingEWString}
\end{figure}

We consider the background $n=1$ electroweak string configuration $\bar{\Psi}$ of Eq.\,\eqref{EW String ansatz} with SM values for $\beta_S$ and $\sin^2\theta_W$, and perturb it with its corresponding negative eigenfunction $\delta\Psi=(\delta H_1, \delta W^-_\mu)$ as we did in Eq. \eqref{eq:InitialPerturbedString} via the numerical procedure presented in Appendix \ref{AppendixNumericalMethods} (in doing so, we also reproduced the stability analysis of \cite{Goodband:1995he}). 
The resulting time evolution is shown in Figure \ref{FigUnwindingEWString} across discrete timestamps. 
Furthermore, to track the decay of the electroweak string, we record the time evolution of the string tension which for the GSW theory is given by
\begin{equation}
\begin{split}
    \mu(t) = \int dx dy \Bigg[  \left( \Pi_H^\dagger \Pi_H + (D_iH)^\dagger (D_i H) \right) &+ \frac{1}{2}\left( E_{W,i}^{a} {E}^{a}_{W,i} + B_{W,i}^aB_{W,i}^a \right) \\[-4pt]
    & + \frac{1}{2}\left( E_{Y,i} {E}_{Y,i} + B_{Y,i}B_{Y,i} \right) + V(H) \Bigg],
\end{split}
\label{GeneralTensionEWString}
\end{equation}
where we made use of the temporal gauge $W_0^a=0$ and $Y_0 = 0$. In this gauge, $\Pi_H = \dot{H}^\dagger$ is the conjugate momentum of $H$, while $W^a_{0i} \equiv E_{W,i}^a$ and $B_{W,i}^a = -\frac{1}{2}\epsilon_{ijk}W_{jk}^a$ are the non-abelian electric and magnetic fields. Additionally, $Y_{0i} \equiv E_{Y,i}$ and $B_{Y,i} = -\frac{1}{2}\epsilon_{ijk}Y_{jk}$ are the abelian hypercharge electric and magnetic fields.

\begin{figure}[t!]
    \centering
    \includegraphics[width=10cm]{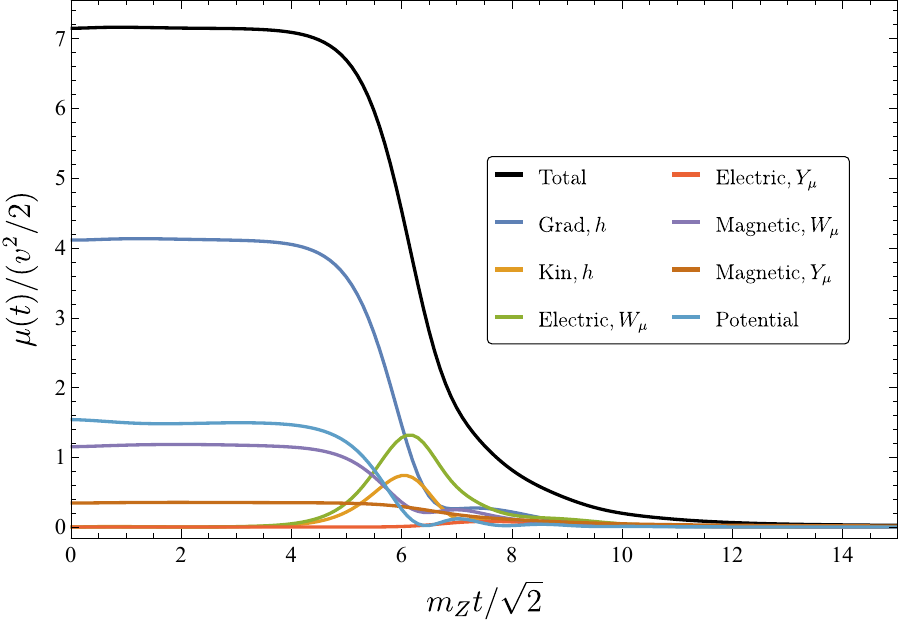}
   \caption{Time evolution of the electroweak string tension $\mu(t)$ for the SM values of $\sqrt{\beta_S} = 1.37$ and $\sin^2\theta_W=0.23$, together with its various energy components (gradient, kinetic, electric and magnetic in $W_\mu^a$ and $Y_\mu$). In order to let the perturbed string converge to its final outcome, we damp the outgoing radiation with a friction of $D=0.8$. Clearly, the electroweak string is unstable and evolves towards the global vacuum where $\mu(t\to\infty)=0$. 
    } 
   \label{FigEWStringEnergyDensities}
\end{figure}

The evolution of the total tension, as well as its various components is displayed in Figure \ref{FigEWStringEnergyDensities}. As we can see from the gauge-invariant energy densities, the energy components of the $Z$-string are all damped and the tension converges to $\mu(t\to\infty)=0$, indicating the final dissipation of the electroweak string.

Similarly to our previous discussion, to describe the decay mechanism of the $Z$-string, it is useful to introduce the $SU(2)$ total magnetic field $B_z^W$ and the hypercharge magnetic field $B_z^Y$
\begin{equation}
    B_z^W = \sqrt{B_{W,z}^a B_{W,z}^a}, \qquad B_z^Y = Y_{xy}
\end{equation}
which are both gauge-invariant observables. The profiles of these two observables are shown among others in Figure \ref{FigUnwindingEWString}.

During the unwinding, we first observe an initial growth of the upper doublet component $H_1$ from $m_Zt/\sqrt{2}\sim5$ onward. This results in a decrease of the gradient, magnetic and potential energy. In particular, we also notice that the hypercharge magnetic field $B_z^Y$ continuously melts, and the hypercharge field $Y_\mu$ persistently decays away: we show this in a gauge-dependent way by plotting $|Y|=(Y_x^2 + Y_y^2)^{1/2}$ in the last panel. As we discuss in the following, the removal of the hypercharge and thus any $U(1)_Y$ configuration is crucial in this decay mechanism.

Interestingly, around times of $m_Zt/\sqrt{2} \sim 6$, we observe a short increase in the $W$ electric (kinetic) energy, which suggests the excitation of a $W^\pm$-condensate in that time window. In order to verify the formation of such a $W^\pm$ condensate, one could make use of the same gauge-invariant quantity $\mathcal{W}^2$ introduced back in Eq. \eqref{W2QuanitityGaugeInvariant}, replacing $\hat{\phi}^a$ by the adjoint vector $\hat{n}^a = - (H^\dagger \sigma^a H)/{H^\dagger H}$.
However, at initial times where $|H(0)|=0$ this quantity is ill-defined, or very sensitive near the core. Therefore, we need to make use of another gauge-invariant description for the $W^\pm$ parametrisation. It turns out that the following quantity:
\begin{equation}
    C_W \equiv \frac{2}{v^2} \sum_i \left| H^T i\sigma^2 D_i H \right|^2
\end{equation}
is gauge-invariant under $SU(2)\times U(1)_Y$ and in a gauge where $H=(0, |H|)^T$, it simplifies to
\begin{equation}
    C_W = \frac{g^2 |H|^4}{v^2} \sum_i W_i^+ W_i^-
\end{equation}
thus relating it to $W^\pm$-condensation. The time evolution of $C_W(t)$ is shown in the sixth panel of Figure \ref{FigUnwindingEWString}. It turns out that the operator $C_W$ only peaks around the core around times of $m_Zt/\sqrt{2} \sim 6$ to 8. Together with the previous observations, this indeed points towards the formation of a $W^\pm$ condensate.

\paragraph{Gauge-equivalence to the vacuum}
The formation of the $W^\pm$ condensate plays an important role in the dissipation of the $Z$-string. In order to study this decay mechanism in more detail, it is useful to focus on the gauge-dependent profiles plotted in Figure \ref{FigUnwindingEWString}.

When the time evolution starts, we notice the simultaneous growth of the $H_1$ instability, followed by the formation of a $W^\pm$ condensate in and around the core of the string. In particular, we find that $H_1$ grows in such a way that it eventually reaches a final state where $|H_1(0)|=v/\sqrt{2}$, i.e., $|H|^2 = |H_1|^2 + |H_2|^2 = v^2/2$ in the core (and thus everywhere else), 
thus canceling all the gradient and potential energy initially stored in the $H_2$ string profile.
Meanwhile, we also observe that the hypercharge component $Y_\mu$ of the $Z$-string spreads out
\footnote{We note that this same process occurs to the gauge field of the semi-local string as presented in Appendix \ref{AppendixSemiLocalString}. However, due to its $SU(2)$ global nature, the unwinding mechanism differs qualitatively.}, so that the final configuration in the core lies entirely in $SU(2)$\,\footnote{Notice that the hypercharge flux is exactly conserved but spreads out in the simulation box.}. 
In addition, the Higgs satisfies $|H|^2=v^2/2$ everywhere. This makes the following element
\begin{equation}
    \Omega_H \equiv \frac{1}{v/\sqrt{2}} \begin{pmatrix}
        H_2 & -H_1 \\
        H_1^\dagger & H_2^\dagger
    \end{pmatrix}  \in SU(2) \iff \det\Omega_H=\left(|H_1|^2 + |H_2|^2\right)/(v^2/2) = 1
     \label{EWGaugeTransform}
\end{equation}
an allowed $SU(2)$ gauge transformation, similarly to the $SU(2)$ metastable string back in Eq. \eqref{SU2GaugeTransformation}. By applying this gauge transformation on the final profiles via
\begin{equation}
    H \to H' = \Omega_H H, \qquad W_\mu = W_\mu^a T^a \to W_\mu' = \Omega_H \left(W_\mu + \frac{i}{g}\partial_\mu\right) \Omega_H^\dagger,
\end{equation}
we find them to be gauge-equivalent\footnote{On the lattice, the gauge transformation $\Omega_H$ is applied on the link variables $U_i$ (cfr. Appendix \ref{subsec:SU2toU1onLattice}) and not on the gauge fields. As such, we find that $U_i(n)\to U_i'(n) = \Omega_H(n) U_i(n) \Omega_H^\dagger(n+\hat{\mu}) = \mathbb{1}_2$, a pure gauge.} to the homogeneous vacuum where $H'=\frac{v}{\sqrt{2}}(0, 1)^T$ and ${W'}_\mu^a = 0$, modulo damped outgoing radiation waves. We have thus illustrated a subtle point about the instability due to $W$-condensation: together with the $H_1$ condensate, and the decay of the hypercharge component $Y_\mu$, the late-time development of the instability makes the electroweak string gauge-equivalent to the vacuum, where the string is no longer present.

By the same arguments this is also the reason why the electroweak string can only be stable very close to the semi-local limit (and $\beta_S<1$), where the $Z$-field is nearly fully aligned in the $U(1)_Y$ group. This makes the collapse of the hypercharge field more difficult to realize, and makes the above argument of the $SU(2)$ gauge transformation invalid since there is a non-vanishing $U(1)_Y$ contribution. 

\paragraph{Electroweak strings of higher winding number} One might be interested to investigate the case of $Z$-strings of higher winding $n>1$ and check whether the instability in the $W$-gauge condensate can somehow be evaded. In \cite{Achucarro:1993bu}, it was shown that the electroweak string of winding $n>1$ with a $W$-condensate is gauge-equivalent to the bare string of a lesser winding $n-1$. This argument, however, was only applied to static solutions with $n>1$. Our results in this Section show how the $n=1$ electroweak string undergoes $W$-condensation until it becomes gauge-equivalent to the homogeneous vacuum. We thus conclude that regardless of the winding, an electroweak string cannot persist and will inevitably dissolve entirely into radiation. 
An electroweak string may be stabilized within the SM by environmental effects such as the presence of strong magnetic fields ~\cite{Garriga:1995fv} or the inclusion of thermal corrections~\cite{Holman:1992rv,Nagasawa:1996gy},
or via the presence of new physics~\cite{Masperi:1993fw,Starkman:2000bq,Starkman:2001tc,Forgacs:2019tbn,Eto:2021dca,Eto:2024xvc}.

\section{Conclusion and outlook}
\label{sec:conclusion}

In this work, we have determined the fate of classically unstable strings in $SU(2)$ gauge theories by following their real-time evolution on the lattice, accounting for their non-linear dynamics and including gauge fields.

For the minimal model realizing $SU(2)\to U(1)\to 1$, we have found three regimes in the parameter space $(\beta_S,\alpha,\eta)$, summarized in Fig.~\ref{MoneyPlot}. Besides the region where the ANO string is stable, the instability identified in Ref.~\cite{Blasi:2026iyq} leads either to a new, classically stable string with a lower tension and a condensate of the second doublet component in its core, or to the complete dissipation of the string. The latter tends to occur when the two symmetry breaking scales are comparable. The existence of the core solutions in the gauged theory, anticipated in Ref.~\cite{Blasi:2026iyq}, is in agreement with the recent results of Ref.~\cite{Chitose:2026zuk}. Importantly, a sizeable part of the parameter space preferred by the PTA signal, $\sqrt{\kappa}\sim 8$, falls in the region where the string develops a core for $g=1$, see Fig.~\ref{fig:MoneyPlotPTA}, or in the region where the string unwinds for smaller gauge couplings.

When no stable core forms, the string unwinds through the growth of a $W$-boson condensate together with the second doublet component, until $|h|^2=v^2$ everywhere. We have shown that the resulting configuration is gauge-equivalent to the homogeneous vacuum, up to outgoing radiation. This process relies on the gauge structure of the theory, and it differs qualitatively from the decay of strings embedded in a global $SU(2)$ theory, such as the semi-local string, where the core widens indefinitely.

Finally, we have shown that the same mechanism is responsible for the decay of the simplest $n=1$ electroweak $Z$-string for the SM values of $\beta_S$ and $\sin^2\theta_W$: the hypercharge component is radiated away and the remaining $SU(2)$ configuration is gauge-equivalent to the vacuum. Together with the known result for $n>1$~\cite{Achucarro:1993bu}, this implies that unstable electroweak strings dissolve entirely for any winding number.

Our results point to several directions for future work. The tunneling rate of metastable strings has so far been computed only for the standard ANO background. In the region where the string has a core, both the tension and the bounce configuration will change, and the decay rate needs to be re-evaluated before a robust comparison with the PTA data can be made. The core may also affect the overall evolution of the network, for instance through friction with the plasma in the early universe, and via a possibly modified intercommutation probability.

\acknowledgments
SB is supported by the Deutsche Forschungsgemeinschaft under Germany's Excellence Strategy---EXC 2121 ``Quantum Universe"---390833306.
MG is supported by FWO - Vlaanderen through grant number 1166626N.
YH is supported by the Japan Society for the Promotion of Science KAKENHI Grant No.~JP26K17155. 
AM is supported in part by the Strategic Research Program and Large Research
Group High-Energy Physics of the Research Council of the Vrije Universiteit Brussel, and
by the FWO project FWO-IRI I000725N ``Empowering Tomorrow's Technological Horizons
for the Einstein Telescope''.
The authors used Claude (Anthropic) and ChatGPT (OpenAI) to assist in checking and editing the manuscript, and take full responsibility for its content. 
\begin{appendices}

\section{Core formation in the low-energy theory}
\label{app:coreEFT}
The development of a core condensate in $h_2$ can be understood intuitively in the low-energy theory where the fields $\phi^a$ and $A_\mu^\pm$ are frozen to their vacuum values: $\phi^a = V \delta^{a3}$ and $A_\mu^\pm=0$. Therefore, this rough argument does not encapsulate the presence of the small $\phi^3$ and $A_\mu^\pm$-condensate in the core. In this low-energy theory only the fields $(h_1, h_2, A_\mu^3)$ are dynamical and the effective theory is captured by:
\begin{equation}
    \mathcal{L}_\text{eff} =| D_\mu^{(3)}h|^2 - \frac{1}{4}F_{\mu\nu}^{3} F^{3\mu\nu} - V_\text{eff}(h_1, h_2)
\end{equation}
for $D_\mu^{(3)}h = (\partial_\mu - ig A_\mu^3 \sigma^3/2)h$ and $F^{3}_{\mu\nu}=\partial_\mu A^{3}_\nu - \partial_\nu A^{3}_\mu$ the now abelian field strength. The effective potential is given by
\begin{equation}
    V_\text{eff} = \lambda\left( |h_1|^2 + |h_2|^2 - v^2 \right)^2 + m_{h_2}^2 |h_2|^2 
\end{equation}
where the portal term has turned into a mass term for $h_2$ with $m_{h_2}^2 = \gamma V^2$.

In this low-energy theory, the ANO string solution is not necessarily classically stable. In particular, its stability depends on the values of $\alpha$ and $\beta_S$ only. It can be shown the potential allows for modified ANO strings solutions\footnote{Due to the topological nature of the string in this low-energy model a full unwinding is not expected.} in which it is energetically favored for the $h_2$ to acquire a vacuum expectation value in the vicinity of the core. This possibility can be explored by considering a generalisation of the ANO string ansatz as:
\begin{equation}
    h_1 = vf(\rho) e^{in\theta}, \quad h_2 = v g(\rho) \quad A^{a}_\mu = \frac{2n}{g\rho}\zeta(\rho)\, \delta^{a,3}\,\delta_{\mu\theta}, \quad \phi^a = V\delta^{a,3}
    \label{Standard string ansatz with core}
\end{equation}
where we now allow $h_2$ to acquire a non-zero value.

A simple estimate for the
formation of a condensate on the $h_2$ scalar profile could be when $\sqrt{2}m_{h_2} \lesssim m_{h_1} \iff 2 \alpha \lesssim \beta_S$.
However, this condition only depends on the minimization of the potential energy, and  neglects the gradient energy stored in the core. Accordingly, it turns out that this delimitation is very rough and the actual separatrix is very sensitive on the micro-physics occurring in the core, and thus on $\beta_S$. However, it provides a first intuition on why a condensate in $h_2$ forms with an extended size given by a scale $\delta_{h_2} \sim m_{h_2}^{-1}$. This is indeed what is observed: decreasing the parameter $\alpha$ will render the condensate formation more extended.

Finally, we also note that this low-energy theory corresponds to that of the semi-local string when $\alpha\to 0$ and relabeling $h_2 \to h_2^\ast$, in which case a global $SU(2)$ symmetry is restored, and the string is no longer topological. In the case of the semi-local string, the instability is entirely driven by $h_2$ and causes its dissipation when classically unstable. See \ref{AppendixSemiLocalString} for the unwinding of the semi-local string.
Meanwhile, with finite $\alpha$ (but smaller than $\beta_S/2$), the theory has a symmetry $U(1)_\mathrm{local}\times U(1)_\mathrm{global}$, spontaneously broken to $U(1)_1$,
where $U(1)_\mathrm{local}$ ($U(1)_\mathrm{global}$) corresponds to the relative (simultaneous) phase rotations of $h_1$ and $h_2$, respectively, while $U(1)_1$ denotes the phase rotation of $h_1$ alone.
Therefore there is a non-trivial first homotopy group $\pi_1$ within this low-energy theory,
which explains why the core string solution does not further dissipate.

Note that this EFT description breaks down once there is a smaller hierarchy, i.e. when $\eta$ becomes smaller. This is exactly what occurs in the cases where the string fully dissipates, and the core no longer exists. 

\section{Dissipation of global non-topological strings}\label{Appendix:UnwindingGlobalStrings}
In this appendix, we consider different non-topological strings which are known to be classically unstable in certain regimes. The strings we consider here are embedded in a global $SU(2)$ theory (we give a particular emphasis on the semi-local string). Contrary to the strings embedded in a gauged $SU(2)$, their decay mechanism is intrinsically different.

\subsection{Global $SU(2)$ strings}\label{Appendix:GlobalSU2String}
As a simple toy model, it is instructive to consider a global string embedded in a global $SU(2)$ theory with a Lagrangian given by
\begin{equation}
    \mathcal{L} = (\partial_\mu H)^\dagger (\partial^\mu H) - \lambda \left(|H|^2 - \frac{v^2}{2}\right)^2,
\end{equation}
where $H=(H_1, H_2)^T$ is a complex Higgs doublet. The rescaled equations of motion ($H\to \frac{v}{\sqrt{2}} H$ and $x\to x/ m_H$ for $m_H=\sqrt{2\lambda}v$) have no parameter dependence:
\begin{equation}
    \ddot{H} - \nabla^2 H = -\frac{1}{2}\left(|H|^2 - 1 \right)H.
\end{equation}
The string solution we consider is that of a global string ansatz on $H_1=\frac{v}{\sqrt{2}}f(\rho) e^{in\theta}$.
A straightforward computation shows that this solution is classically unstable to perturbations in $H_2$, regardless of the values of $v$ or $\lambda$. 

\begin{figure}[t!]
    \centering
    \includegraphics[width=15cm]{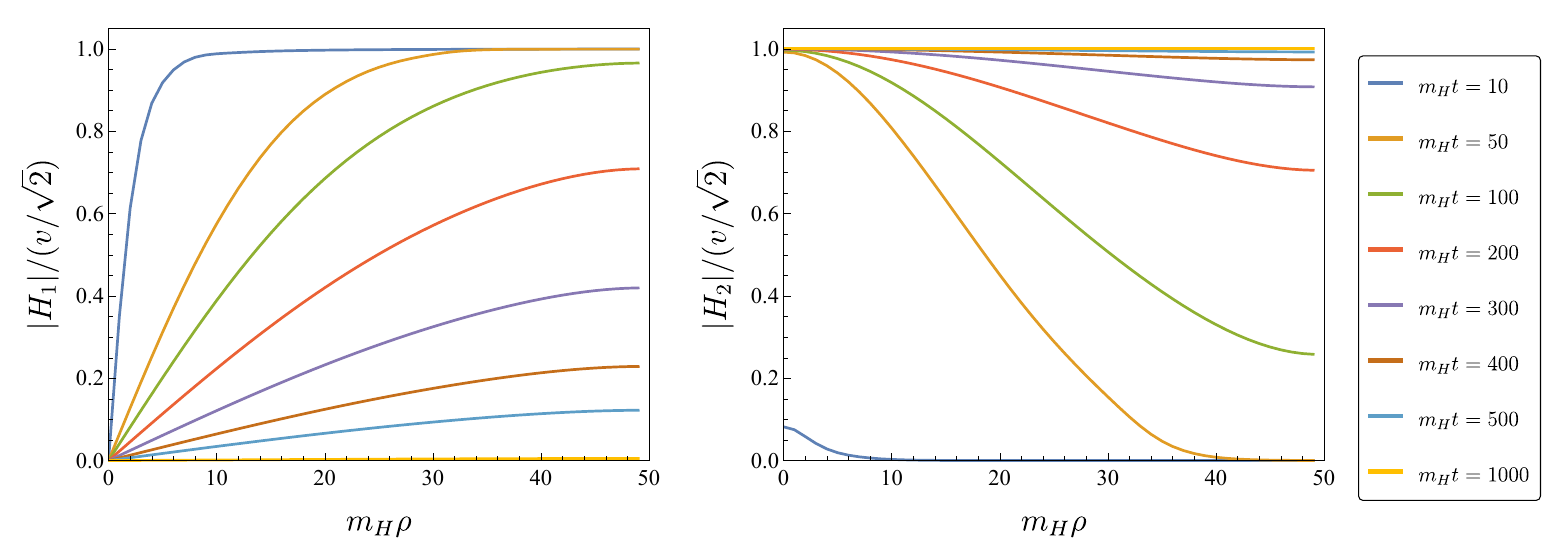}
    \caption{Unwinding of the global $SU(2)$ string in $H_1$ via a growth of the $H_2$ component, which forces the widening of the $H_1$ string core resulting in the lowering of the gradient energy and eventually the potential energy such that $|H_1|^2 + |H_2|^2 = v^2/2$.
    }
    \label{FigUnwindingGlobalSU2String}
\end{figure}

Via a numerical time evolution, we find that such a $H_2$ perturbation triggers the decay of the string according to the time evolution presented in Fig.~\ref{FigUnwindingGlobalSU2String}. The decay mechanism is such that the initial perturbation in $H_2$ grows and pushes the profile in $H_1$ outwards, effectively deconfining the $H_1$ string core. This process continues as time passes, and in principle stops once it reaches an IR cut-off distance. In our case, we used the boundary of the lattice box as the cut-off, and continued the simulation with Neumann boundary conditions (see Appendix \ref{Appendix:boundary_conditions}). 
This decay process ultimately results in an outgoing radiation in the shape of a growing cylinder centred around the string.

The same process occurs if we add an extra abelian gauge field, as done in the model of the semi-local string in the next section.

\subsection{Semi-local strings}\label{AppendixSemiLocalString}
The more relevant example of a string embedded in a $SU(2)$ global model is that of the semi-local string. This theory consists of a global $SU(2)$ symmetry, and includes an extra gauge group $U(1)_Y$. It can be related to the electroweak model of Eq. \eqref{eq:electroweak_lagrangian} in the limit of $g\to 0$ or $\sin^2\theta_W\to 1$. The corresponding theory is given by
\begin{equation}
    \mathcal{L} = (D_\mu H)^\dagger (D^\mu H) - \frac{1}{4}Y_{\mu\nu} Y^{\mu\nu} - \lambda \left( |H|^2 - \frac{v^2}{2} \right)^2
\end{equation}
with $D_\mu H = (\partial_\mu - ig'Y_\mu/2)H$. Similarly, to the electroweak string, one can define an ansatz that embeds a string solution via:
\begin{equation}
    H = \frac{v}{\sqrt{2}}\begin{pmatrix}
        f(\rho) e^{in\theta} \\ 0
    \end{pmatrix}, \qquad Y_\mu = \frac{2n}{g' \rho}\zeta(\rho) \,\delta_{\mu\theta}
\end{equation}
where we once again denote\footnote{In contrast to the electroweak string, we now parametrize the string on $H_1$ instead of $H_2$. However, both configurations are equivalent since they can be related by a global $SU(2)$ transformation.} $H=(H_1, H_2)^T$. The profiles $f(\rho)$ and $\zeta(\rho)$ or computed numerically from the equations of motion. As studied previously in \cite{Vachaspati:1991dz, Hindmarsh:1991jq, Achucarro:1992hs,Benson:1993at}, denoting the Higgs mass by $m_H=\sqrt{2\lambda}v$ and the gauge field mass by $m_Y=g'v/2$,  the semi-local string is stable for $\beta_S = (m_H/m_Y)^2=8\lambda/g'^2\le1$, but becomes unstable once $\beta_S>1$. A stability analysis tells us that the instability is triggered by a small fluctuation in $\delta H_2$.

\begin{figure}[t!]
    \centering
    \includegraphics[width=15cm]{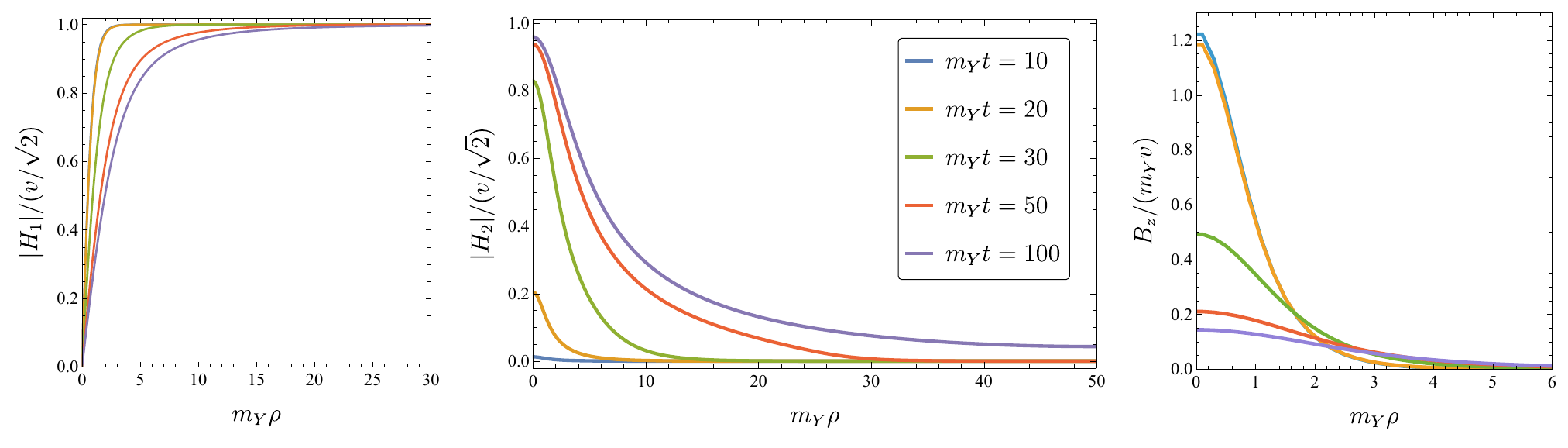}
    \caption{Unwinding of the $\beta_S=2$ semi-local string via a growth of the $H_2$ component, which forces the widening of the $H_1$ string core resulting in the lowering of the gradient energy and eventually the potential energy such that $|H_1|^2 + |H_2|^2 = v^2/2$. This is accompanied by a melting of the magnetic field $B_z$.
    }
    \label{FigSemiLocalStringUnwinding}
\end{figure}

As was done explicitly in \cite{Achucarro:1992hs}, we perturb the semi-local string in $H_2$, and study its dynamical evolution. Our simulations confirm that the perturbation gets damped when $\beta_S<1$, whereas it amplifies as soon as $\beta_S>1$. We present the numerical evolution in the case of $\beta_S=2$ in Figure \ref{FigSemiLocalStringUnwinding}. We observe that the profiles in $H_1$ and $H_2$ reproduce the same unwinding mechanism presented previously in Appendix \ref{Appendix:GlobalSU2String}: the perturbation in $H_2$ grows, resulting in the opening of the high-gradient profile in $H_1$. This process goes on until it reaches a cut-off, in our case the boundary of the lattice box. Depending on the boundary conditions (Neumann), the profiles may converge towards the vacuum  $H=\frac{v}{\sqrt{2}}\:(0, 1)$. However, in the case of the semi-local string we stop the simulations not too long after the widening reaches the boundaries of the box in order to avoid undesired effects from reflected waves of the gauge field, but late-time simulations show a similar convergence to the vacuum as in Figure \ref{FigUnwindingGlobalSU2String}.

In addition to the widening of the scalar profiles, we observe the damping and outwards spreading of the magnetic field $B_z=Y_{xy}$ as shown in the uttermost right panel of Figure \ref{FigSemiLocalStringUnwinding}. Since the magnetic field density can be related to the string core size, this means that the melting of the unstable string indeed results in the deconfining of the string core, leaving outgoing radiation waves behind.

\paragraph{A note on the core solution} 
The $H_2$ instability of the semi-local string can be related to the same instability that gives rise to the core formation of the $SU(2)$ model of Section \ref{Section SU2U1 model definition}. In the unstable regime, there is no reason for the $\delta H_2$ perturbation to stop its widening. However, as explained in Appendix \ref{app:coreEFT}, for the low-energy theory of $SU(2)$, the portal potential term results in a mass term for $h_2$ via $m_{h_2}^2 |h_2|^2$ which enforces the $\delta h_2$ perturbation to eventually stop growing, resulting in a core formation around the string core of size $\sim m_{h_2}^{-1}$, which we do not observe for the semi-local string case.

\section{Numerical methods for the classical evolution}\label{AppendixNumericalMethods}
This appendix aims to highlight the numerical methods employed for the classical evolution of the perturbed strings. We start by reviewing some useful definitions of gauge lattice field theory targeted at the $SU(2)$ gauge theory introduced in Section \ref{Section SU2U1 model definition}, and also explain the implementation of the electroweak string of Section \ref{sec:dissipation_ew} in $SU(2)\times U(1)_Y$. Afterwards, the used time integrator to evolve the fields is explained, as well as energy conservation and the Gauss' constraints which we monitor to ensure validity of the output simulations. Lastly, we review the initial conditions and mention the boundary conditions used. 
The following discussions are based on \cite{Figueroa:2020rrl, Rothe:1992nt, Gattringer:2010zz, Bhusal:2025lvm}. 

\subsection{$SU(2)$ gauge theory on the lattice}
\label{subsec:SU2toU1onLattice}
\paragraph{Link variables} In order to construct a gauge invariant action on the lattice, the Lie algebra-valued gauge fields $A_\mu^a$ must no longer be viewed as the central quantities. Instead, the group-valued Wilson lines become the central focus of the lattice theory. The (continuum) Wilson lines define a parallel transport from one point $x$ in spacetime to another $y$. On the lattice, the Wilson lines become link variables and can be seen as parallel transporters between two adjacent lattice sites $x$ and $x+\hat{\mu}$. The links are defined as:
\begin{equation}
    U_\mu(n) \equiv \exp\left( -ig\, dx_\mu\, A_\mu(n+\hat{\mu}/2) \right) \equiv \exp\left( -ig\, dx_\mu\, A_\mu^a(n+\hat{\mu}/2) T^a \right)
    \label{Link definition}
\end{equation}
and connects the lattice site $n+\hat{\mu}$ to its neighbor lattice site $n$ by a parallel transport along this very line. Note that no summation of repeated indices is implied in the definition. The link variable can thus be seen as the edge connecting the lattice site $n+\hat{\mu}$ to $n$. Accordingly, when initialized, the gauge field must be evaluated at the midpoint $n+\hat{\mu}/2$ of this edge. See later discussion on the initial conditions. The Hermitian of the link variable $U_\mu^\dagger(n)$ is then given by an edge connecting lattice site $n$ to $n+\hat{\mu}$. By unitarity $U_\mu(n)U_\mu^\dagger(n) = 1$.

In what follows, we shall make use of the temporal gauge $A_0^a = 0$ such that $U_0 = 1$ and we only need to focus on the spatial links $U_i(n)$.

\paragraph{Link variables as quaternions} Since the link variables are $SU(2)$ matrices, a convenient way to store them is via their quaternion representation:
\begin{equation}
    U\in SU(2) \implies U = u_0 \mathbb{1}_2 + i\sum_{i=1}^3  u_i \sigma^i \equiv (u_0, u_1, u_2, u_3)  
\end{equation}
for $u_\mu$ four real numbers normalized to $\sum_{\mu} u_\mu^2 = 1$. In this basis, the unit quaternions are represented by $\mathbb{1}_2$ and $2iT^a$ with $T^a=\sigma^a/2$ such that $\text{Tr}(T^aT^b)=\delta^{ab}/2$. Accordingly the trace of $U$, its Hermitian conjugate $U^\dagger$, and a matrix multiplication $U_1\cdot U_2$ between two $SU(2)$ elements can easily be defined as simple quaternion operations on the four-dimensional real vector $u_\mu$. Similarly, the complex matrix exponential of $U$ is also performed on the quaternion components. 

\paragraph{Field strength and plaquettes} In order to define the field strength $F_{\mu\nu}$ on the lattice, one considers the smallest closed string loop of links, which goes in a little square. This quantity is known as the plaquette and is defined as:
\begin{equation}
    U_{\mu\nu} = U_{\mu}(n) U_\nu(n+\hat{\mu}) U_\mu^\dagger(n+\hat{\nu}) U_\nu^\dagger(n)
\end{equation}
The plaquette measures the local curvature in internal space via a sequence of parallel transports. With the definition of the link and plaquette, it is not difficult to show that the continuum field strength $F_{\mu\nu} = F_{\mu\nu}^a T^a$ can be approximated on the lattice as
\begin{equation}
    F_{\mu\nu}(n) = \frac{i}{2g dx_\mu dx_\nu} \left(U_{\mu\nu}(n) - U_{\mu\nu}^\dagger(n) \right), \quad F_{\mu\nu}^a = 2\,\text{Tr}(F_{\mu\nu} T^a).
    \label{eq:FmunuaFromPlaquettes}
\end{equation}

\paragraph{$SU(2)$ gauge invariant lattice action}
In order to obtain the covariant equations of motion on the lattice, it is useful to discretize the continuum action \eqref{Lagrangian full theory OWN model}. Defining $S^\text{lat} = \int dt L^\text{lat}(t) = \int dt \sum_n dx^2 \mathcal{L}(n,t)$ we obtain a 2D lattice Lagrangian given by
\begin{align}
    L^\text{lat}/dx^2 = &\frac{1}{2}\sum_m (D_0\phi(m))^{a} (D_0 \phi(m))^a - \frac{1}{2}\sum_{m, i} (D_i^+ \phi(m))^a (D_i^+ \phi(m))^a \nonumber \\ &+ \sum_m (D_0h(m))^\dagger D_0 h(m) - \sum_{m,i} (D_i^+ h(m))^\dagger (D_i^+ h(m)) - \sum_m V(\phi(m), h(m))  \nonumber \\
    &+\frac{1}{2} \sum_{m,i} E_i^a(m) E_i^a(m) - \frac{4}{g^2 dx^4} \sum_m \sum_{i<j} \left( 1 - \frac{1}{2}\text{Re}\left[\text{Tr}\left( U_{ij}(m) \right)\right] \right)  \label{Lattice Lagrangian}
\end{align}
where the gradients are discretized via forward finite differences $D_i^+h$ and $D_i^+ \phi$:
\begin{align}
    D_i^+ h(n) &= \left( U_i(n)h(n+\hat{i}) - h(n) \right)/dx \\
    D_i^+\phi(n)& = \left( U_i(n)\phi(n+\hat{i})U_i^\dagger(n) - \phi(n) \right)/dx
\end{align}
since $h$ transforms in the fundamental, and the $\phi=\phi^a T^a$ triplet in the adjoint representation. For later usage, the backward finite differences denoted $D_i^-$ act as:
\begin{align}
    D_i^- h(n) &= \left( h(n) - U_i^\dagger(n-\hat{i}) h (n-\hat{i}) \right)/dx \\
    D_i^-\phi(n)& = \left( \phi(n) - U_i^\dagger(n-\hat{i})\phi(n-\hat{i})U_i(n-\hat{i}) \right)/dx
\end{align}
Note that for simplicity, we assume a homogeneous square grid and therefore we denoted the lattice constant simply by $dx\equiv dx_i$.
This lattice action reproduces the continuum action with an accuracy of $\mathcal{O}(dx^2)$. Due to symmetry, in our case, $i=x,y$ since we are only looking at a two-dimensional perpendicular cross-section of an infinitely long string aligned with the $z$-axis and the problem can therefore be restricted on the two-dimensional $xy$-plane.

\paragraph{Equations of motion on the lattice}
The equations of motion which we use to evolve the field and links on the lattice can be obtained by variation of the lattice action in $h^\dagger(n)$, $\phi^a(n)$ and $U_i(n)$:
\begin{align}
    \ddot{h}(n) &= D_i^{+} D_i^- h(n)  -2 \lambda \left( |h(n)|^2 - v^2 \right) h(n) - \gamma \left( \phi^a(n)T^a - V/2 \right)^2 h(n) \\
    \ddot{\phi}^a (n) &= (D_i^+ D_i^- \phi(n))^a  - 4 \tilde{\lambda}\left( \phi^b\phi^b(n) - V^2 \right) \phi^a(n) \\&\qquad \qquad \qquad \quad\:\:\:- \gamma h^\dagger(n)\left( \tfrac{1}{2}\phi^a(n) - V\, T^a \right) h(n) \nonumber\\
    \ddot{A}_i^a(n) &= \sum_{j\neq i} \frac{2i}{gdx^3} \text{Tr}\left[ \left( U_{ji}(n) - U_j^\dagger(n-\hat{j})U_{ji}(n-\hat{j}) U_j(n-\hat{j})  \right)T^a \right] \\ &- \frac{2g}{dx} \epsilon^{abc} \phi^b(n) \text{Tr}\left[ \left( U_i(n)\phi(n+\hat{i})U_i^\dagger(n) -\phi(n) \right) T^c \right] +\frac{2g}{dx}\text{Im}\left[ h^\dagger(n) T^a U_i(n) h(n+\hat{i}) \right] \nonumber
\end{align}
These define the lattice versions of the equations of motion listed in Eqs. \eqref{EOM Full own model in h}-\eqref{EOM Full own model in A}.

If the fields are rescaled according to $\Psi \to \tilde{\Psi}=\Psi/v$ and the coordinates according to $x\to \tilde{x} = m_Z x = gv x/\sqrt{2}$, the resulting dimensionless equations only contain a $(\beta_S, \alpha, \eta, \beta_M)$ dependence as shown below:
\begin{align}
    \ddot{h}(n) &= D_i^{+} D_i^- h(n)  -\frac{\beta_S}{2}\left( |h(n)|^2 - 1\right) h(n) - \frac{2\alpha}{\eta} \left( \phi^a(n)T^a - \tfrac{1}{2}\sqrt{\eta/2} \right)^2 h(n) \label{Rescaled EoM h}\\
    \ddot{\phi}^a (n) &= (D_i^+ D_i^- \phi(n))^a  - \beta_M\left( \phi^b\phi^b(n) - \eta/2 \right) \phi^a(n) \label{Rescaled EoM phi}\\  &\qquad\qquad\quad\qquad\quad- \frac{2\alpha}{\eta} h^\dagger(n)\left( \tfrac{1}{2}\phi^a(n) - \sqrt{\eta/2}\, T^a \right) h(n) \nonumber\\
    \ddot{A}_i^a(n) &= \sum_{j\neq i} \frac{\sqrt{2}i}{dx^3} \text{Tr}\left[ \left( U_{ji}(n) - U_j^\dagger(n-\hat{j})U_{ji}(n-\hat{j}) U_j(n-\hat{j})  \right)T^a \right] \label{Rescaled EOM Aia}\\ &- \frac{2\sqrt{2}}{dx} \epsilon^{abc} \phi^b(n) \text{Tr}\left[ \left( U_i(n)\phi(n+\hat{i})U_i^\dagger(n) -\phi(n) \right) T^c \right] +\frac{2\sqrt{2}}{dx}\text{Im}\left[ h^\dagger(n) T^a U_i(n) h(n+\hat{i}) \right] \nonumber
\end{align}
where we dropped the tildes for convenience. Note that all quantities correspond to their dimensionless version. In particular, the exponential of the link variables must also be rescaled accordingly: $U_i = \exp( - i\sqrt{2}  d\tilde{x} \tilde{A}_i  )$.

\subsection{$SU(2)\times U(1)_Y$ gauge theory on the lattice}
The electroweak theory \eqref{eq:electroweak_lagrangian} can be discretised on the lattice in a similar fashion. It differs from the previous model due to the absence of the adjoint scalars, but now contains an extra $U(1)_Y$ gauge field via the hypercharge field $Y_\mu$. This means that we now have two sets of links variables: one set of matrix-valued $SU(2)$ links $U_i^{W}$ and another set of abelian $U(1)_Y$ links, which we denote as $U_\mu^Y$. The former links are the same as the ones introduced previously, while the latter are now mere complex phases of $Y_\mu$:
\begin{equation}
    U_i^{Y} = \exp\left(-i \frac{g'}{2}dx \:Y_i \right)
\end{equation}
where it differs in its abelian nature, and in the gauge coupling\footnote{In the case of the semi-local string model $SU(2)_\text{global}\times U(1)_Y$ of Appendix \ref{AppendixSemiLocalString}, the $U_i^Y$ links are the only ones needed for a gauge-invariant lattice theory.}. Here we also make use of a temporal gauge $Y_0 = 0$ such that $U_0^{Y} = 1$ and we thus only consider the spatial links $U_i^{Y}$. 

By the same construction as previously, the equations of motion \eqref{eq:EOM_electroweakH}-\eqref{eq:EOM_electroweakY} are discretised on the lattice via:
\begin{align}
    \ddot{H}(n) &= D_i^+ D_i^-H(n) - 2\lambda\left( |H(n)|^2-\frac{v^2}{2} \right)H(n) \\
    \ddot{W}_i^a(n) &= \sum_{j\neq i}\frac{2i}{g dx^3}\text{Tr}\left[ \left( U_{ji}^W(n) - U_j^{W\dagger}(n-\hat{j})U_{ji}^W(n-\hat{j})U_j^W(n-\hat{j}) \right) T^a \right] \\
    &+ \frac{2g}{dx} \text{Im}\left[H^\dagger(n) T^a U_i^Y(n)U_i^W(n)H(n+\hat{i})\right] \\
    \ddot{Y}_i(n) &= \frac{2}{g' dx^3}\sum_{j\neq i} \text{Im}\left[ U_{ji}^Y(n) - U_{ji}^Y(n-\hat{j}) \right] + \frac{g'}{dx} \text{Im}\left[ H^\dagger(n)U_i^Y(n)U_i^WH(n+\hat{i}) \right]
\end{align}
where 
\begin{align}
    D_i^+H(n) &= (U_i^Y(n)U_i^W(n)H(n+\hat{i}) - H(n))/dx \\
    D_i^- H(n) &= (H(n) - U_i^{Y\dagger}(n-\hat{i})U_i^{W\dagger}(n-\hat{i})H(n-\hat{i}) )/dx
\end{align}
Finally, we note that after rescaling $\tilde{x}=m_Zx/\sqrt{2}$ and $H\to \frac{v}{\sqrt{2}}\tilde{H}$, only a parameter dependence on the weak mixing angle $\theta_W$, together with $\beta_S = (m_H/m_Z)^2$ remains in the equations.

\subsection{Staggered leapfrog time integration}\label{Sec:Leapfrog}
With the covariant equations of motion in hand, we now discretize time on a staggered grid and evolve the fields via a leapfrog time integrator. We split the discussion in the scalar fields part, and in the links evolution part. 

\paragraph{Adding friction} For reasons mentioned in Section \ref{Sec:FateOfANO}, we include a friction term in the above equations of motion. This term also speeds up the physical relaxation into the core or vacuum by damping the outgoing radiations. We thus include in every equation a friction force term (i.e. on the right hand side)  $-D\dot{\Psi}$ for $\Psi \in \{h, \phi^a, A_i^a\}$. We typically take $D=0.8$ in units of $m_Z$, but also considered different values as a crosscheck.

\paragraph{Scalar field sector} In order to evolve the scalar fields, we denote $\psi=h, \phi^a$. The fields $\psi(t)$ are placed on the time grid $t, t+dt, \ldots$, while the field velocities $\dot{\psi}$ (or equivalently their conjugate momenta) are placed on a staggered time grid $t-dt/2, t+ dt/2, \ldots$. The fields and field derivatives are then evolved according to the leapfrog rule, as well as the Crank-Nicolson method which takes into account the extra friction terms:
\begin{align}
    \psi(t) &= \psi(t-dt) + dt\, \dot{\psi}(t-dt/2) + \mathcal{O}(dt^2) \\
    \dot{\psi}(t+dt/2) &= \left(\frac{1 - D \, dt/2}{1+D\, dt/2}\right)\dot{\psi}(t-dt/2) + \left(\frac{dt}{1+ D\, dt/2}\right)
    \ddot{\psi}(t) + \mathcal{O}(dt^2)
\end{align}
where $\ddot{\psi}(t)$ is obtained by using the previous equations, namely Eqs. \ref{Rescaled EoM h} and \ref{Rescaled EoM phi}. 

\paragraph{Gauge field sector} For the gauge field sector we evolve the link variables $U_i(t)$ and the gauge field velocities $\dot{A}_i^a$. These are evolved according to:
\begin{equation}
    U_i(t+dt) = \exp\left( - ig \,dt\,dx \dot{A}_i(t+dt/2)  \right) U_i(t) + \mathcal{O}(dt^2),
\end{equation}
where $A_i = A_i^a T^a$. Finally, the gauge field velocities are evolved similarly to the scalar field velocities as:
\begin{equation}
    \dot{A}_i^a(t+dt/2) = \left(\frac{1 - D \, dt/2}{1+D\, dt/2}\right)\dot{A}_i^a(t-dt/2) + \left(\frac{dt}{1+ D\, dt/2}\right)
    \ddot{A}_i^a(t) + \mathcal{O}(dt^2),
\end{equation}
where $\ddot{A}_i^a$ is obtained via Eq. \eqref{Rescaled EOM Aia}. 

\paragraph{Initialization of field velocities} Starting from initial conditions on the fields $\Psi(t=0)$ for $\Psi\in \{h, \phi^a, A_i^a\}$, and on the field velocities $\dot{\Psi}(t=0)$ (which we specify in the next section), a first half time step is needed to be performed on the field velocity in order to obtain $\dot{\Psi}(dt/2)$ as an initial condition instead. We do this via:
\begin{equation}
    \dot{\Psi}(t=dt/2) = \dot{\Psi}(t=0) + \frac{dt}{2}\ddot{\Psi}(t=0),
\end{equation}
which is consistent with the leapfrog scheme as it translates into $\mathcal{O}(dt^2)$ in the $\Psi$ equations.

\subsection{Initial conditions}
The initial conditions for $h_1$ (and $h_1^\dagger$) and $A^3_i$ are those given by the ANO string ansatz of Eq. \eqref{EqANOStringAnsatz}.
The initial conditions on the gauge fields are translated into initial conditions on the link variables via Eq. \eqref{Link definition}. All other fields are set to zero in the background: ${h}_2 = {\phi}^1 = {\phi}^2 = {A}_\mu^1 = {A}^2_\mu = 0$, but are initialized as the eigenmodes of the stability analysis corresponding to the lowest eigenvalue $\omega^2$ (negative if unstable): see \cite{Blasi:2026iyq}. This corresponds to the perturbation vector $\delta\Psi = (\delta h_2, \delta \phi^-, \delta A_\mu^-)$ and its Hermitian conjugate. We recall from our previous analysis in \cite{Blasi:2026iyq} that the ansatz on the perturbations are  
\begin{align}
    \delta h_2(x) &= s_l(\rho)e^{il\theta} , &\delta A^{-}_{\uparrow} &= iw_{\uparrow\, l-n}(\rho)e^{i(l-n-1)\theta}, \\
     \delta \phi^-(x) &= a_{l-n}(\rho)e^{i(l-n)\theta},   &\delta A^{-}_{\downarrow} &= -iw_{\downarrow\, l-n}(\rho)e^{i(l-n+1)\theta}, \label{Ansatz 4 perturbation full model}
\end{align}
The considered instability for the $n=1$ string, arises in the $l=0$ channel, which we adopt throughout this work. Since we work in Cartesian coordinates on our grid, it is convenient to re-express the above spin basis gauge field perturbations in a Cartesian basis:
\begin{align}
    \delta A_x^1 = \text{Re}\left( \delta A_\uparrow^- + \delta A_\downarrow^- \right), \quad \delta A_y^1 = \text{Re}\left( i\left( \delta A_\uparrow^- + \delta A_\downarrow^- \right) \right) \\
    \delta A_x^2 = \text{Im}\left( \delta A_\uparrow^- + \delta A_\downarrow^- \right), \quad \delta A_y^2 = \text{Im}\left( i\left( \delta A_\uparrow^- + \delta A_\downarrow^- \right) \right) 
\end{align}
The initial perturbations are then set as the above expressions multiplied by a small dimensionless factor $\epsilon$, which we standardly take to be $\epsilon=0.01$:
\begin{equation}
    h_2 = \epsilon \delta h_2, \quad \phi^{1,2} = \epsilon \delta \phi^{1,2} ,\quad A_i^{1,2} = \epsilon \delta A_i^{1,2},
\end{equation}
where the perturbation $\delta\Psi$ is normalized according to its $L_2$-norm. 

Finally, all initial field velocities $\dot{\Psi}(t=0) = 0$ are set to zero.

\subsection{Gauss constraint and energy conservation}
In order to be sure about the validity of the numerical results, we continuously monitor the conservation of Energy (via the Hamiltonian) and the conservation of charge (via the Gauss' constraints).

\paragraph{Energy conservation}
In the frictionless case $D=0$, the total energy must remain constant. For the unwinding metastable string the tension we monitor is that of Eq. \eqref{GeneralTensionString}, while for the electroweak string it is given by \eqref{GeneralTensionEWString}. 

Accordingly, it is worth mentioning, that for example for the metastable string, the magnetic fields are evaluated via the plaquettes using Eq. \eqref{eq:FmunuaFromPlaquettes}:
\begin{equation}
    B_z^a(n) = F_{xy}^a(n)= 2\text{Tr}\left[\frac{i}{2gdx^2 } \left( U_{xy}(n) - U_{xy}^\dagger(n)\right) T^a \right].
\end{equation}
The same identity is applied for the other types of magnetic fields.

We also note that the tension $\mu(t)$ is evaluated at time $t$ such that for the field velocities we take the average between its value at $t-dt/2$ and $t+dt/2$ via $\dot{\Psi}(t)\equiv (\dot{\Psi}(t-dt/2) + \dot{\Psi}(t+dt/2))/2$.

\begin{figure}[t!]
    \centering
    \includegraphics[width=7.3cm]{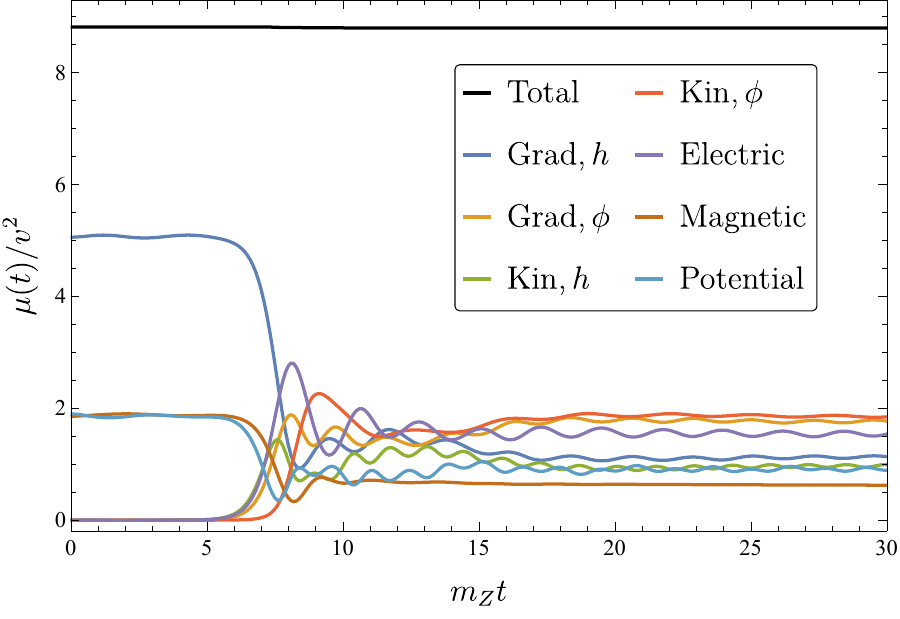}
    \includegraphics[width=7.3cm]{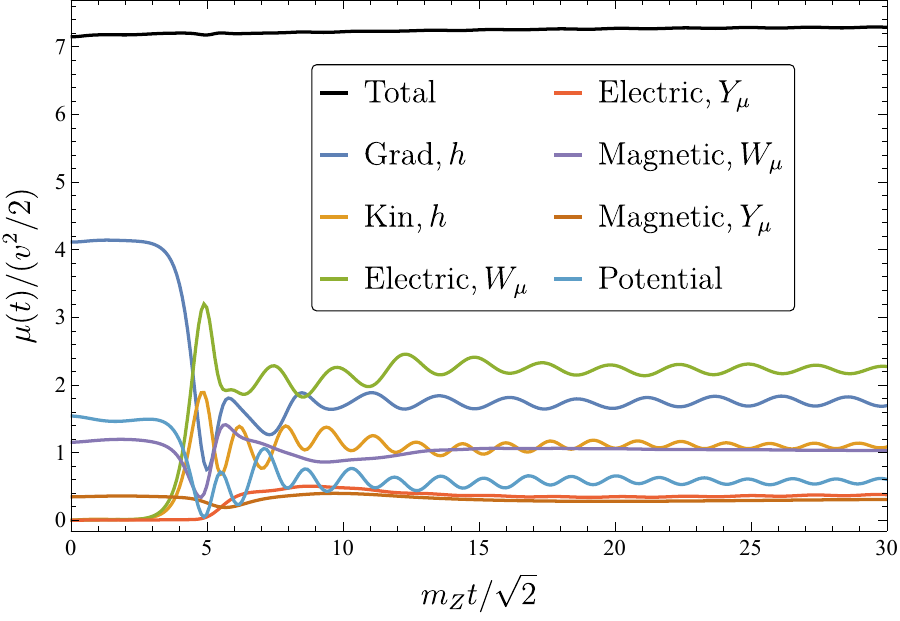}
    \caption{\textbf{Left}: Total energy conservation and the evolution of individual energy components for the unwinding metastable string. Corresponding to the frictionless ($D=0$) tension evolution of Figure~\ref{FigEDensityUnwindingString}, this serves as a consistency check of the equations while capturing the outgoing radiation after string dissipation. \textbf{Right}: Analogous total energy evolution corresponding to the unwinding $Z$-string tension evolution in Figure~\ref{FigEWStringEnergyDensities} for $D=0$.
}
    \label{fig:energy_conservation_D0}
\end{figure}

In Figure \ref{fig:energy_conservation_D0}, we present the analogous Figures \ref{FigEDensityUnwindingString} and \ref{FigEWStringEnergyDensities}, but this time in the frictionless case $D=0$. This clearly shows that the numerical implementation above respects the conservation of total energy. In addition, it also clearly shows the outgoing waves of radiation as the string dissipates and releases all its energy content.

\begin{figure}[t!]
    \centering
    \includegraphics[width=7.3cm]{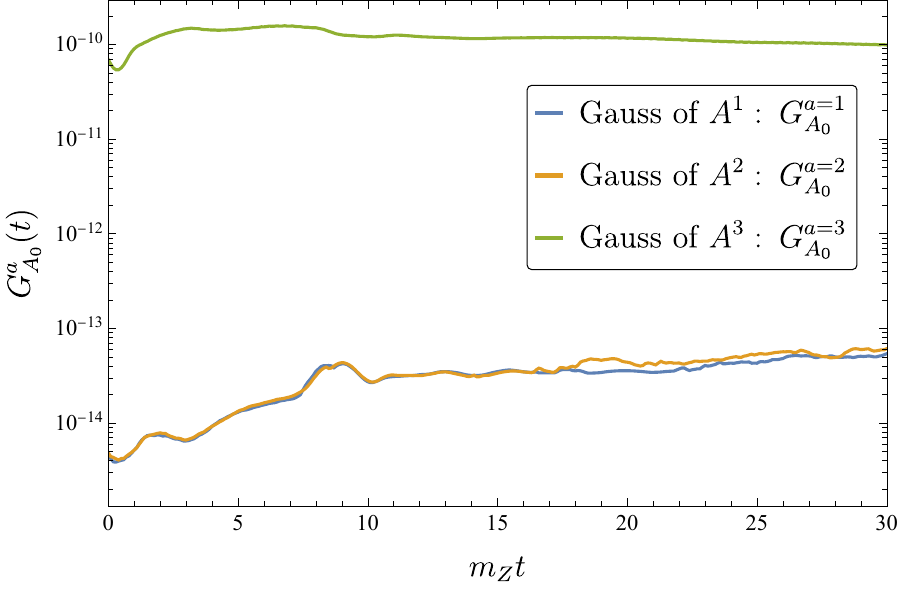}
    \includegraphics[width=7.3cm]{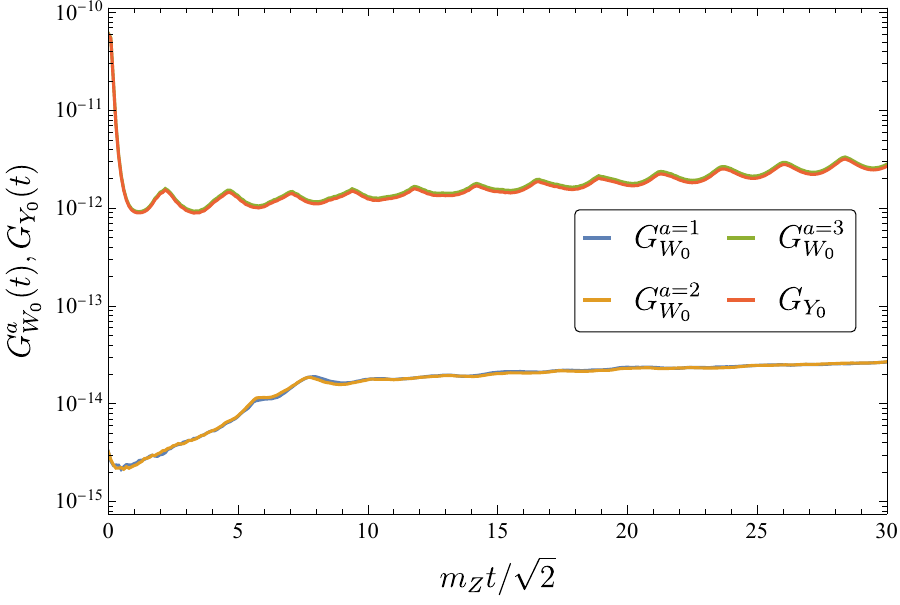}
    \caption{\textbf{Left:} Gauss constraints $G_{A_0}^a(t)$ corresponding to the decay of the metastable string of Section \ref{sec:dissipation_meta}, as computed via Eq. \eqref{eq:Gauss_constraint}. \textbf{Right:} analogous Gauss constraints $G_{W_0}^a(t)$ and $G_{Y_0}(t)$ for the decaying string of Section \ref{sec:dissipation_ew}. }
    \label{fig:Gauss_constraints}
\end{figure}

\paragraph{Gauss constraint} The Gauss constraint corresponds to the $\mu=0$ component of the continuum gauge field equations. For the $SU(2)$ model of Section \ref{Section SU2U1 model definition}, we monitor the lattice version of the $\mu=0$ component of Eq. \eqref{EOM Full own model in A}. It is obtained by variation of the lattice action \eqref{Lattice Lagrangian} with respect to $A_0^a$. This yields three Gauss equations which need to be monitored throughout the numerical evolution:
\begin{align}
    \frac{2}{dx} \sum_i &\text{Tr}\left[ \left( \dot{A}_i(n) - U_i^\dagger(n-\hat{i}) \dot{A}_i(n-\hat{i}) U_i(n-\hat{i}) \right) T^a \right] \nonumber \\ & = - g\epsilon^{abc}\phi^b(n) \dot{\phi}^c(n) +  2g\text{Im}\left( h^\dagger(n) T^a \dot{h}(n) \right)
\end{align}
Denoting the left hand side of this Gauss equation by $\text{LHS}_{A_0}^a$ and the right hand side by $\text{RHS}_{A_0}^a$, we monitor the Gauss violations in both an absolute and relative measure: 
\begin{equation} 
G_{A_0}^a(t) \equiv \text{max}\left( \max_{n} \left| \tilde{\text{LHS}}_{A_0}^a(t,n) - \tilde{\text{RHS}}_{A_0}^a (t,n)\right|, \quad \frac{\braket{ \left| \text{LHS}_{A_0}^a(t) - \text{RHS}_{A_0}^a (t)\right| }}{\braket{ \left| \text{LHS}_{A_0}^a(t) + \text{RHS}_{A_0}^a(t) \right| }} \right), 
\label{eq:Gauss_constraint}
\end{equation}
where the tildes are to be understood as the rescaled, dimensionless equations. Ideally, the Gauss constraints should equal to zero at all times for all $a=1,2,3$. Note that we evaluate this quantity at time $t$ such that for the field velocities we take the average between its value at $t-dt/2$ and $t+dt/2$ via $\dot{\Psi}(t)\equiv (\dot{\Psi}(t-dt/2) + \dot{\Psi}(t+dt/2))/2$. The Gauss constraint evolution in time is presented in the left panel of Figure \ref{fig:Gauss_constraints} for the unwinding benchmark of Table \ref{tab:benchmarkPoints}.

For the electroweak string, we have similar Gauss constraints, which we denote $G^a_{W_0}$ for the three $W_\mu^a$ $SU(2)$ gauge fields (the $\mu=0$ component of Eq. \eqref{eq:EOM_electroweakW}), and an additional constraint $G_{Y_0}$ from the hypercharge sector (the $\mu=0$ component of Eq. \eqref{eq:EOM_electroweakY}). The Gauss constraints for the unwinding electroweak string of Section \ref{sec:dissipation_ew} are presented in the right panel of Figure \ref{fig:Gauss_constraints}.

\subsection{Boundary conditions}\label{Appendix:boundary_conditions}
The problem at hand forces us to use an open boundary box, and the usage of periodic boundary conditions is not adapted due to the winding of the string configuration. Therefore, we have the choice in using among others Dirichlet boundary conditions forcing the fields to remain at their vacuum values at spatial infinity, or use Neumann boundary conditions, making the fields a priori more constant in the vicinity of the boundary. 

The vacuum Dirichlet boundary conditions consist in enforcing the string asymptotic values
\begin{equation}
    h = v e^{in\theta}\begin{pmatrix}1 \\ 0\end{pmatrix},\quad \phi^a=V \delta^{a 3}, \qquad A_\mu^a = \frac{2n}{g\rho}\delta^{a3}\delta_{\mu\theta}
\end{equation}
for the metastable string. For the electroweak string the vacuum Dirichlet boundary conditions are:
\begin{equation}
    H = \frac{v}{\sqrt{2}}e^{in\theta}\begin{pmatrix}0\\1\end{pmatrix},\quad Z_\mu = \frac{2n}{g_Z\rho}\delta_{\mu\theta}, \quad A_\mu = W_\mu^\pm = 0
\end{equation}
at the boundaries of the box. On the other hand, the Neumann boundary conditions enforce:
\begin{equation}
    \partial_n\Psi = 0
\end{equation}
at the boundaries where $n$ is the direction normal to the boundary. Both the Neumann and Dirichlet conditions yield the same short-term result (core or unwinding), but they differ in the late-time evolution where the outgoing radiations hits the boundary of the box. In our simulations, we use vacuum Dirichlet boundary conditions on the gauged $SU(2)$ model, as well as on the electroweak string. We only use Neumann for the $SU(2)$ global string and the semi-local string of Appendix \ref{Appendix:UnwindingGlobalStrings}. This is because in the latter, one can observe the full late-time unwinding when the opening profiles reach the boundary of the box.

\end{appendices}

\bibliographystyle{JHEP}
\bibliography{sample.bib}

\end{document}